\pdfoutput=1
\documentclass[sigconf,nonacm]{acmart}

\usepackage{etoolbox}
\makeatletter
\patchcmd{\@mkauthors@iii}
  {\par}{\space}
  {}{\PackageError{compactauthors}{Patch 1 failed}{}}
\patchcmd{\@mkauthors@iii}
  {\par}{\unskip,\space}
  {}{\PackageError{compactauthors}{Patch 2 failed}{}}
\makeatother

\usepackage{graphicx,xcolor}
\usepackage{amsmath}
\usepackage{booktabs}
\usepackage{tabularx}
\usepackage{multirow}
\usepackage{pifont}
\newcommand{\cmark}{\ding{51}}
\newcommand{\xmark}{\ding{55}}
\usepackage{titletoc}

\setcopyright{none}
\newcommand{\sid}{\mathrm{SID}}
\definecolor{darkgreen}{rgb}{0.0, 0.8, 0.0}
\definecolor{backred}{RGB}{255, 190, 190}
\definecolor{backblue}{RGB}{210, 230, 250}
\definecolor{backgreen}{RGB}{137, 215, 188}
\definecolor{backyellow}{RGB}{251, 218, 195}

\definecolor{cvprblue}{rgb}{0.21,0.49,0.74}

\begin{document}

\title[LLM-based Industrial Generative Retrieval]{From Pretrained LLMs to Industrial Generative Retrieval: Adaptation, Personalization, and Efficiency}

\author{Zida Liang}
\authornote{These authors contributed equally.}
\author{Shuhang Chen}
\authornotemark[1]
\author{Wencai Ye}
\authornotemark[1]
\author{Chaoyi Wang}
\authornotemark[1]
\author{Wenbin Luo}
\authornotemark[1]

\author{Wenjin Wu}
\authornote{Corresponding author.}

\author{Peng Jiang}

\affiliation{%
  \institution{Kuaishou Technology}
  \city{Beijing}
  \country{China}
}

\renewcommand{\shortauthors}{Liang et al.}

\begin{abstract}

Pretrained large language models (LLMs) offer new opportunities for industrial generative retrieval by generating semantic identifiers (SIDs) directly from user context. However, adapting them to production systems presents three challenges: acquiring domain knowledge and recommendation capabilities while preserving general-purpose abilities, effectively leveraging long textual user profiles under limited input budgets, and supporting high-throughput candidate generation.

To address these challenges, we propose \textbf{KAD}, a unified LLM-based framework for industrial generative retrieval. First, WideTuning expands pretrained feed-forward networks with trainable channels to provide additional adaptation capacity. Combined with multi-task continued pretraining and retrieval supervised fine-tuning, it supports SID grounding, domain knowledge acquisition, and personalized retrieval while aiming to limit degradation of pretrained capabilities. Second, we compress long global user profiles into a small set of soft tokens and introduce InterGate, a lightweight interaction-driven gating mechanism that dynamically weights each soft token through intermediate-layer residual fusion. Third, GRBeam enables efficient wide-beam SID generation for hybrid-attention LLMs by exploiting stateless suffix replay to reduce decoding-state memory overhead.

An online A/B test on Kuaishou shows that KAD increases revenue by \textbf{2.23\%} in e-commerce advertising scenarios. KAD is now deployed across these scenarios on the Kuaishou App, serving over 400 million users daily. Project page: https://github.com/Greek-Guardian/KADllm.

\end{abstract}

\maketitle

\section{Introduction}

Pretrained large language models (LLMs) have demonstrated
remarkable capabilities in language
understanding~\cite{brown2020language},
world knowledge acquisition~\cite{petroni2019language},
and complex reasoning~\cite{chen2026mathflow,chen2026cogflow},
opening up new opportunities for personalized
recommendation~\cite{chen2024hllm,liu2026onerecthink}.
Recent work on generative recommendation combines pretrained
linguistic knowledge with collaborative and behavioral
signals~\cite{he2025plum,ye2026align3gr,onerecteam2026onereason}.
However, industrial advertising retrieval demands more than
the alignment of pretrained LLMs with recommendation tasks~\cite{onerecteam2026onereason}.
The central challenge lies in \textit{efficiently translating
the rich knowledge and expressive capacity of pretrained LLMs
into effective personalized retrieval}~\cite{he2025plum,xue2026gr4ad,li2025leadre}.

\begin{figure*}[t]
    \centering
    \includegraphics[width=\textwidth]{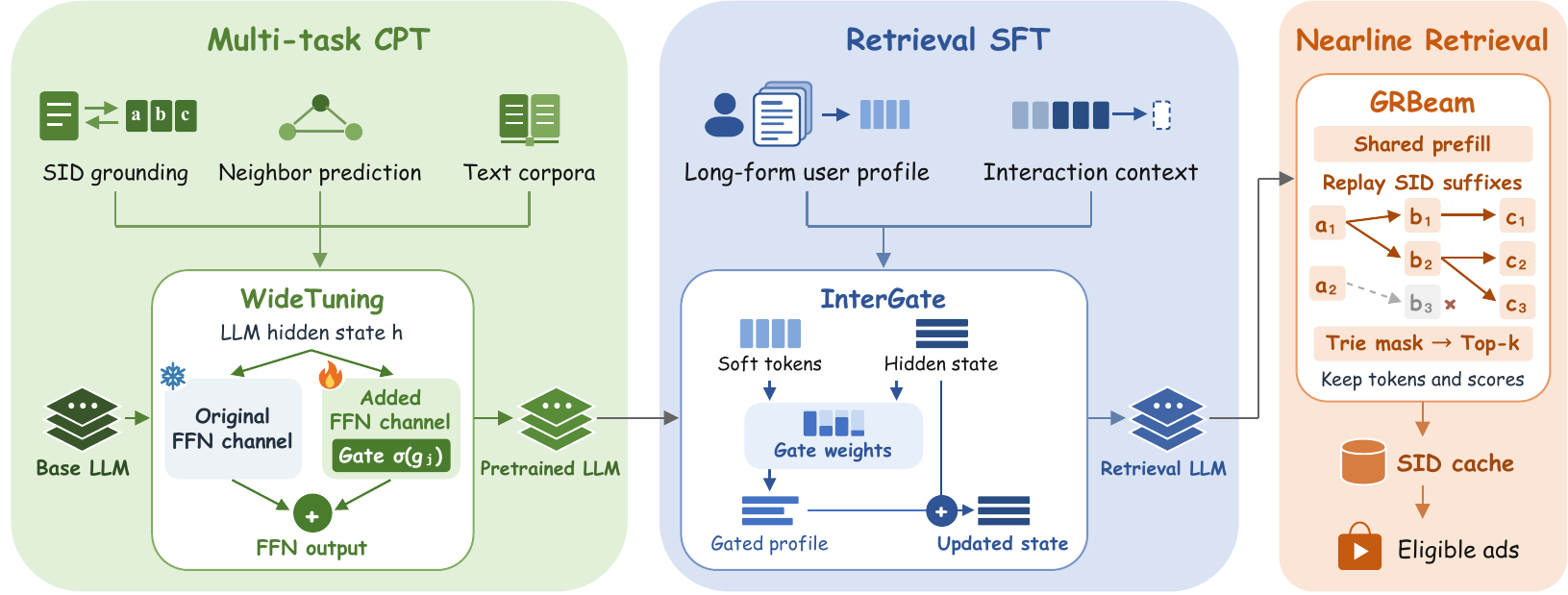}
    \caption{
    \textbf{Overview of our industrial generative retrieval
    framework.}
    During multi-task continued pretraining, WideTuning freezes all
    original model parameters and trains 64 new channels in each
    widened FFN along with the new vocabulary rows.
    Retrieval supervised fine-tuning (SFT) updates all parameters
    from the resulting checkpoint. The interaction context combines
    sequences of user actions with e-commerce text. A separate
    encoder and token adapter compress the user profile into four
    soft tokens. InterGate uses the current hidden state to
    weight these tokens for a residual update.
    GRBeam replays each beam's short SID suffix from a shared prompt
    state. The nearline system caches candidates for online lookup.
    }
    \label{fig:pipeline}
\end{figure*}

Despite their rich linguistic and world knowledge,
pretrained LLMs lack direct associations between their
acquired knowledge and the item representation space
of industrial recommendation systems.
In SID-based generative recommendation~\cite{rajput2023generative,
he2025plum,ye2026align3gr}, items are represented by
discrete semantic identifiers (SIDs), whose underlying
semantics are not inherently accessible to pretrained LLMs.
Adapting LLMs to this paradigm therefore requires
establishing semantic associations between item identifiers (Item IDs)
and their underlying content, as well as learning
domain-specific recommendation behavior.
However, acquiring new knowledge through parameter updates
may interfere with previously acquired knowledge and
general-purpose capabilities~\cite{onerecteam2026onereason,
zhou2025openonerec}.
This creates an inherent dilemma: \textbf{the pretrained
capabilities that make LLMs attractive for recommendation
are themselves vulnerable to recommendation-specific
adaptation}.
Rather than replacing pretrained knowledge with
domain-specific knowledge, effective adaptation should
extend the model's capabilities while minimizing
interference with its existing knowledge.

Beyond domain adaptation, personalized retrieval requires
the model to use individual preferences when generating
candidate SIDs~\cite{li2025leadre,ye2026align3gr}.
Global user profiles capture long-term and cross-domain interests that recent
interactions alone may miss~\cite{ramos2024userprofiles,zheng2024llmtrsr}.
Including these lengthy profiles in the prompt increases
inference costs, motivating the use of compact continuous
representations~\cite{liao2024llara,shan2025rellax,chen2026tokenfactory}.
With input-layer conditioning, user preferences reach deeper
hidden states through successive Transformer blocks.
Even for a single user, different candidate SID paths may
reflect different interests. As decoding progresses, the model
may therefore need to draw on different parts of the same
profile. The challenge is to
\textbf{efficiently represent rich user information and
effectively leverage it for personalized generative retrieval
under limited computational budgets}.

Furthermore, unlike conventional text generation,
industrial generative retrieval requires a large set
of valid candidates rather than a single output sequence,
necessitating wide beam search under stringent latency
and throughput constraints~\cite{yang2026onela,
xue2026gr4ad}.
Although general-purpose inference optimizations
have substantially improved LLM serving
efficiency~\cite{dao2024flashattention2,kwon2023pagedattention},
maintaining beam-specific decoding states introduces
additional memory overhead as the beam width increases.
This overhead is particularly important for hybrid-attention
LLMs, whose recurrent states must be managed across
beam candidates.
Meanwhile, SID-based retrieval exhibits a distinctive
workload characterized by long shared user contexts
and extremely short generated suffixes.
\textbf{This asymmetry creates an opportunity to trade
limited suffix recomputation for reduced persistent
decoding-state storage}, rather than maintaining
independent decoding histories throughout beam search.
Exploiting this workload structure is essential for
efficient large-scale candidate generation under
practical serving constraints.

To address these challenges, we propose \textbf{KAD},
a unified framework that adapts pretrained LLMs for
industrial-scale generative advertising retrieval,
as illustrated in Figure~\ref{fig:pipeline}.
KAD first adapts the pretrained LLM through multi-task
continued pretraining (CPT). During this stage,
\textbf{WideTuning} adds trainable channels to feed-forward
layers while keeping the original parameters frozen.
This allows the model to acquire domain-specific
knowledge and ground semantic identifiers with minimal
interference to its pretrained capabilities.
We then fine-tune the adapted model to predict the SID of the
next ad a user engages with. The model encodes the user's
interaction context, which includes recent ad interactions,
shopping history, and e-commerce text. We compress the user's
global profile into four soft tokens and add their weighted
sum to the hidden state through a residual connection.
As the model reads the history and generates
the SID, \textbf{InterGate} uses the hidden state at each position
to weight each soft token independently. Once candidate paths
diverge, the model can emphasize different interests within the
same profile.
At inference time, \textbf{GRBeam} exploits the asymmetry
between long shared user contexts and short SID suffixes
to trade lightweight recomputation for substantial
memory savings during wide beam search.

Our main contributions are summarized as follows:
\begin{itemize}

\item We present \textbf{KAD}, a unified framework for adapting
pretrained LLMs to industrial generative advertising retrieval,
integrating domain adaptation, user-profile conditioning,
and efficient candidate generation.

\item We introduce \textbf{WideTuning}, which expands pretrained
FFNs with trainable channels for domain adaptation and SID
grounding while keeping the original parameters frozen during
continued pretraining. We further propose \textbf{InterGate},
which dynamically weights compact user-profile soft tokens
through intermediate-layer residual fusion without extending
the input sequence.

\item We develop \textbf{GRBeam}, a wide-beam inference engine
for hybrid-attention LLMs. By replaying short SID suffixes from
shared prompt states, it trades limited recomputation for
reduced persistent decoding-state memory.

\item We validate KAD through offline experiments, system
benchmarks, and an online A/B test on Kuaishou, which shows a
\textbf{2.23\%} lift in e-commerce advertising revenue.
KAD is deployed across these scenarios on the Kuaishou App,
serving over 400 million users daily.

\end{itemize}

\section{Related Work}
\label{sec:related_work}

\subsection{LLM Adaptation for Recommendation}

Following TIGER~\cite{rajput2023generative}, recent studies
have explored adapting pretrained LLMs to SID-based
generative recommendation~\cite{he2025plum,zhou2025openonerec,
liu2026onerecthink,onerecteam2026onereason}.
Existing approaches bridge the gap between linguistic
knowledge and collaborative semantics through multi-level
alignment~\cite{zheng2024lcrec,ye2026align3gr},
vocabulary initialization~\cite{chen2026gti}, and
continued pretraining~\cite{he2025plum,zhou2025openonerec}.
However, acquiring domain-specific knowledge can interfere
with pretrained capabilities~\cite{shirkavand2026catalognative,
onerecteam2026onereason}.
To mitigate such interference, prior work has explored
low-rank adaptation~\cite{hu2021lora}, architectural
expansion~\cite{wu2024llamapro,zhang2026cortex}, and
expert specialization~\cite{shirkavand2026catalognative}.
Despite these advances, how to efficiently accommodate
new SID semantics and collaborative knowledge while
preserving pretrained capabilities remains an open
challenge in industrial generative recommendation.

\subsection{Personalization through User Conditioning}

LLM-based recommender systems incorporate user preferences
through textual interaction histories~\cite{bao2023tallrec},
relevance-based selection of historical behaviors~\cite{lin2024rella},
and natural-language summaries and profiles~\cite{zheng2024llmtrsr,
ramos2024userprofiles}.
To reduce the computational overhead of lengthy textual
inputs, recent studies explore continuous user representations
through hierarchical representation learning~\cite{chen2024hllm},
collaborative embedding alignment~\cite{liao2024llara},
and soft prompting with collaborative signals~\cite{shan2025rellax}.
Recent advances in token compression and representation
learning further enable compact encoding of diverse
contextual signals~\cite{chen2026tokenfactory,
ge2024icae,cheng2024xrag}.
However, while these approaches improve representation
efficiency, how to dynamically regulate the contribution
of compressed user information across autoregressive
decoding steps remains underexplored in generative
recommendation.

\subsection{Efficient Generative Retrieval}

Efficient inference is critical for industrial generative
retrieval under large candidate budgets.
General-purpose LLM inference optimizations improve
attention computation~\cite{dao2024flashattention2} and
KV cache management~\cite{kwon2023pagedattention}.
For generative retrieval, recent studies accelerate
trie-constrained decoding~\cite{su2026static,
anandakumar2026flashtrie}, incorporate metadata-aware
constraints~\cite{fofadiya2026routingtrie}, and improve
candidate generation through system-level and kernel
optimizations~\cite{pun2026optimize} and reward-guided
decoding~\cite{yang2026rgd}.
More recently, OneLA~\cite{yang2026onela} addresses
the memory overhead of wide-beam search in linear-attention
models by sharing prompt states and maintaining compact
beam-specific transition records.
However, the trade-off between decoding-state storage
and recomputation remains underexplored for hybrid-attention
LLMs, particularly in SID-based retrieval characterized
by long shared contexts and short generated suffixes.

\section{Methodology}

In industrial advertising systems, the retrieval stage selects a
personalized set of candidates from a large ad inventory for
downstream ranking. Our generative retrieval framework, \textbf{KAD},
uses a pretrained LLM to generate the semantic identifiers (SIDs)
of candidate ads from user context. The pipeline comprises two
training stages for domain adaptation and personalized modeling,
followed by efficient nearline inference.
We first adapt the pretrained LLM through multi-task CPT with
\textbf{WideTuning}. In this stage, the model learns
to associate SIDs with ad content and acquires domain-specific
knowledge. We then fine-tune the adapted model
to predict the SID of the next ad a user engages with. Given the
user's recent ad interactions and shopping history, \textbf{InterGate}
dynamically adjusts the contribution of the user's global profile
as the model generates the SID.
To keep LLM inference off the critical path of online requests,
KAD precomputes candidates in a nearline pipeline. \textbf{GRBeam}
uses wide-beam search to generate a ranked list of SIDs for each
user. We map these SIDs to ads and cache the resulting candidate
lists for online filtering and ranking.

\subsection{Domain Adaptation with WideTuning}
\label{sec:sid_adaptation}

\noindent\textbf{Multi-task continued pretraining to bridge the semantic gap.} 
A pretrained LLM can interpret an ad's description but has yet to
associate its newly introduced SID with the concepts in that
description~\cite{he2025plum,zheng2024lcrec}. Grounding and personalized retrieval answer different questions.
Grounding connects an SID to the content it denotes. Retrieval
estimates which item a particular user will engage with next.
Direct retrieval SFT must infer both from interactions, which
provide only indirect evidence about an item's meaning.

For \emph{item SID grounding}, we pair the
three-token SID $s_i$ of each item $i$ with its description $t_i$,
which combines the video caption with the product caption when available.
We train in both directions because the model must generate SIDs
as retrieval targets and interpret the SIDs in user histories.
For the same item $i$, the two prediction losses are
\begin{equation}
 \ell_\theta(s_i\mid t_i) \quad\text{and}\quad
 \ell_\theta(t_i\mid s_i),
 \label{eq:sid_alignment}
\end{equation}
where $\ell_\theta(y\mid x)$ is the autoregressive negative
log-likelihood of the target sequence $y$ given $x$.
Building on Align$^3$GR~\cite{ye2026align3gr}, we extend this
bidirectional supervision to \emph{user SID grounding}
by pairing each user description with a four-token user SID
drawn from a separate vocabulary.

\emph{Neighbor prediction} supplies lists of related
entities. Item lists reflect semantic similarity or collaborative
behavior, and user lists reflect semantic similarity. In the
archived training examples, the prompt specifies the relation
and the target contains an ordered list of SIDs. The query SID
was stored separately and omitted from the rendered prompt.
These examples thus expose the model to co-occurring SIDs
within a list but provide no explicit query-to-neighbor mapping.

We complement SID-based supervision with \emph{commerce-domain
text} tasks that link short-video content to products, creators,
and potential user interests. For example, the model learns to
generate product descriptions and creator profiles from video
descriptions and to identify which aspects of a video may appeal
to users. For \emph{general-language rehearsal}, we mix
instruction, reasoning, and dialogue examples with the domain
data to help preserve the LLM's general capabilities during CPT.
We combine all five types of supervision in a single CPT stage,
sampling from 12 data sources according to the weights in
Appendix~\ref{app:cpt-mixture}.
With source probabilities $q_j$ and per-source example
distributions $\mathcal D_j$, the prediction loss is
\begin{equation}
 \mathcal L_{\mathrm{data}}=
 \sum_j q_j\,\mathbb E_{(x,y)\sim\mathcal D_j}
 [\ell_\theta(y\mid x)] .
 \label{eq:sid_cpt}
\end{equation}

\noindent\textbf{WideTuning to mitigate knowledge interference.}
General-language rehearsal provides supervision for retaining
pretrained capabilities. If all parameters are trainable, however,
domain and general-language examples update the same weights.
Learning new catalog associations can then interfere with
instruction following and
reasoning~\cite{zhou2025openonerec,shirkavand2026catalognative}.
The associative memory view of feed-forward networks
(FFNs)~\cite{geva2021ffnmemories,meng2022locating} suggests a way
to accommodate new associations. Each intermediate channel
responds to patterns in the input and contributes a learned vector
to the output. Building on this observation and prior work on model
expansion~\cite{zhang2026cortex}, we propose \textbf{WideTuning},
which gives the model additional FFN channels for catalog
associations. Each new channel can learn both a pattern to detect
and a vector to add to the residual stream. This motivates expanding
the FFN while retaining the original computation as a fixed branch.
Whether the learned additions preserve general capabilities is an
empirical question.
We expand the intermediate width of a bias-free SwiGLU
FFN~\cite{shazeer2020glu} from $m$ to $m+r$ by appending $r$ rows
to each of the gate and up projection matrices and $r$ columns
to the down projection matrix. For input $h\in\mathbb{R}^{d}$,
we can thus write the output of the widened FFN as
\begin{equation}
\begin{aligned}
f(h) &= f_{\mathrm{orig}}(h)+f_{\mathrm{incr}}(h),\\
f_{\mathrm{orig}}(h) &= W_d\bigl[
  \operatorname{SiLU}(W_g h)\odot W_u h
\bigr],\\
f_{\mathrm{incr}}(h) &= W'_d\bigl[
  \operatorname{SiLU}(W'_g h)\odot W'_u h
\bigr].
\end{aligned}
\label{eq:ffn}
\end{equation}
Here, $W_g,W_u\in\mathbb{R}^{m\times d}$ and
$W_d\in\mathbb{R}^{d\times m}$ are the pretrained matrices.
The added parameters $W'_g,W'_u\in\mathbb{R}^{r\times d}$ and
$W'_d\in\mathbb{R}^{d\times r}$ increase the parameter count by
$3dr$ per widened FFN while leaving the hidden dimension $d$
unchanged. During CPT, we freeze all pretrained parameters and
train only the added FFN channels and the new SID rows in the
input embeddings and output projection.

\par\medskip
\noindent\textbf{One dense FFN at inference.}
The two terms in Equation~\ref{eq:ffn} can be evaluated by a single
SwiGLU block. Stack the input projections vertically and concatenate
the output projections horizontally:
\begin{equation}
 \widetilde W_g=\begin{bmatrix}W_g\\W'_g\end{bmatrix},\quad
 \widetilde W_u=\begin{bmatrix}W_u\\W'_u\end{bmatrix},\quad
 \widetilde W_d=\begin{bmatrix}W_d&W'_d\end{bmatrix}.
 \label{eq:sid_ffn_stacked}
\end{equation}
Since SiLU and multiplication act elementwise,
$\widetilde W_d[\operatorname{SiLU}(\widetilde W_g h)
\odot\widetilde W_u h]$ equals $f(h)$ exactly.
LoRA~\cite{hu2021lora} parameterizes low-rank updates to existing
matrices. WideTuning expands the intermediate feature space itself.
In our reference configuration, widening the last 17 FFNs from
3,584 to 3,648 channels adds 3.34M backbone parameters
(Table~\ref{tab:adaptation_retention}).

Freezing the pretrained weights preserves $f_{\mathrm{orig}}(h)$
for a fixed input $h$. Even on general text, however,
$f_{\mathrm{incr}}(h)$ can alter the hidden states passed to
subsequent layers. To regulate this contribution at each token,
we exploit the sigmoid factor in $\operatorname{SiLU}(x)=x\sigma(x)$.
Let $g=W'_g h$ and $u=W'_u h$, and let $w'_j$ denote column $j$
of $W'_d$. Expanding Equation~\ref{eq:ffn} over the added channels gives
\begin{equation}
 f_{\mathrm{incr}}(h)
 =\sum_{j=1}^{r}\underbrace{\sigma(g_j)}_{\text{gate}}
   (g_j u_j)\,w'_j,
 \label{eq:sid_ffn_expert_gate}
\end{equation}
where $\sigma$ is the sigmoid function. For each added channel $j$,
$\sigma(g_j)$ scales the vector $(g_j u_j)w'_j$ as a function of
the current hidden state. Each term acts as a small gated expert: its sigmoid controls
how strongly the channel writes in direction $w'_j$. Several
channels can contribute simultaneously. The gates are intrinsic
to SwiGLU and depend only on the current hidden state.
The same channels can therefore respond differently across
tasks and SID positions (Table~\ref{tab:wt_gates}).

\par\medskip
\noindent\textbf{What freezing preserves.}
For a fixed $h$, let $v_j(h)=(g_j u_j)w'_j$ and
$\epsilon(h)=\max_j\sigma(g_j)$. The triangle inequality gives
\begin{equation}
 \|f(h)-f_{\mathrm{orig}}(h)\|_2
 \leq \epsilon(h)\sum_{j=1}^{r}\|v_j(h)\|_2 .
 \label{eq:wt_bound}
\end{equation}
When the sum is bounded, closing the gates makes the local
perturbation arbitrarily small. A low mean gate alone gives no
such guarantee: a single active channel can have a large output.

At the end of CPT, explicitly zeroing every added contribution recovers
the pretrained hidden states layer by layer for inputs drawn from
the original vocabulary. The frozen output rows then yield
exactly the pretrained logits on that vocabulary. Normalizing
over the expanded vocabulary can still change probabilities.
Full-parameter retrieval SFT can subsequently change the original weights. With the gates active,
we measure retention directly (Table~\ref{tab:adaptation_retention})
and test sensitivity to the added channels by scaling their
outputs (Figure~\ref{fig:wt_strength}).

\subsection{Personalized Retrieval with InterGate}

\noindent\textbf{Retrieval SFT for personalized SID generation.}
During multi-task CPT, the LLM learns how SIDs relate to ad
content and how items relate to one another. In retrieval supervised
fine-tuning (SFT), we train the model on observed interactions to
predict the SID of the next ad a user engages with. We initialize the retriever
from the CPT checkpoint and update all LLM parameters, including
those frozen during CPT.

Given the context $x_u$ of user $u$ and the target ad's SID
$s_i=(s_{i,1},\ldots,s_{i,K_i})$, we maximize the conditional
likelihood
\begin{equation}
p_\theta(s_i\mid x_u)
=\prod_{k=1}^{K_i}
p_\theta(s_{i,k}\mid x_u,s_{i,<k}).
\label{eq:sid_retrieval_sft}
\end{equation}
The user context $x_u$ consists of the \emph{interaction context}
and a long-form global user profile $b_u$. The interaction context
includes sequences of recent ad interactions and shopping activity
along with related e-commerce text.

\noindent\textbf{InterGate for context-adaptive profile fusion.}
Our global user profiles are long-form descriptions of user
attributes and behavior across organic content, e-commerce,
and advertising (see Appendix~\ref{app:user-profile} for an
example). Together, these signals capture long-term interests
and purchasing preferences that may be difficult to infer from
recent interactions alone. Prior work includes profile text
directly in the prompt~\cite{ramos2024userprofiles,zheng2024llmtrsr},
which substantially increases inference costs for long profiles.

Following xRAG~\cite{cheng2024xrag}, we use an embedding
model $E$ to encode $b_u$ offline. A trainable token adapter
$A_\theta$ maps the resulting embedding to $M$ soft tokens
in the LLM's hidden space,
\begin{equation}
Z_u=A_\theta(E(b_u))=[z_{u,1},\ldots,z_{u,M}]^\top
\in\mathbb{R}^{M\times d},
\label{eq:softtoken}
\end{equation}
where $d$ is the LLM hidden dimension. We keep $Z_u$ separate
from the input sequence. The model accesses $Z_u$ only through
intermediate-layer residual fusion.
Appendix~\ref{app:intergate-config} gives a reference configuration.

The soft tokens remain fixed as the model reads the user's
history and generates the SID, but their relevance may change.
For example, two candidate paths for the same user may reflect
different interests. We introduce \textbf{InterGate} to let the
hidden state at each position determine how much each soft
token contributes to the residual update.

At each position $t$ in the main sequence, InterGate computes
a separate gate for each soft token $z_{u,j}$ based on its
interaction with the current hidden state $h_t\in\mathbb{R}^d$.
To reduce the cost of scoring each pair, we project both vectors
into a shared space of dimension $d_g\ll d$,
\begin{equation}
\begin{aligned}
p_{u,j} &= W_p\operatorname{RMSNorm}(z_{u,j}),\\
q_t &= W_h\operatorname{RMSNorm}(h_t),
\end{aligned}
\label{eq:compatibility_projection}
\end{equation}
where $W_p,W_h\in\mathbb{R}^{d_g\times d}$ are trainable.
A shared MLP scores each pair using the two projections, their
element-wise product, and their absolute difference,
\begin{equation}
\begin{aligned}
c_{t,j} &= [p_{u,j}\Vert q_t\Vert
p_{u,j}\odot q_t\Vert |p_{u,j}-q_t|],\\
g_{t,j} &= \sigma\bigl(\operatorname{MLP}(c_{t,j})\bigr),
\end{aligned}
\label{eq:dynamic_gate}
\end{equation}
where $\Vert$ denotes concatenation and $\sigma$ maps each
score independently to a scalar gate in $(0,1)$.

Several soft tokens may be useful at once, or recent
interactions may already convey the user's intent. Independent
sigmoid gates let the model emphasize multiple tokens or
suppress the entire residual update. We apply the gates to
the original full-dimensional tokens,
\begin{equation}
\tilde h_t=h_t+\frac{\gamma}{M}\sum_{j=1}^{M}g_{t,j}z_{u,j},
\qquad t\in\mathcal{M}_{\mathrm{main}},
\label{eq:dynamic_fusion}
\end{equation}
where $\gamma$ sets the residual scale and
$\mathcal{M}_{\mathrm{main}}$ contains the non-padding positions
in the prompt and the SID tokens read so far.
With the fixed factor $1/M$, halving all gates halves
the residual update. Normalizing by the sum of the gates would
leave the update unchanged.

All beams for a request reuse $z_{u,j}$ and $p_{u,j}$.
They share the same gates at the final prompt position when
predicting $\sid_1$. At subsequent steps, InterGate recomputes
the gates from the current hidden state, which depends on the
SID prefix $s_{i,<k}$ already generated
(Appendix~\ref{app:beam-gates}).

\subsection{GRBeam: An Inference Engine for SID Beam Search}
\label{sec:sid_serving}

GRBeam is an end-to-end inference engine for wide-beam SID
retrieval with hybrid-attention LLMs. Hundreds of candidate paths
share a long user context $x_u$ and diverge for only two or three
tokens. We exploit this asymmetry within each request, even when
users share no prompt tokens. A batch has fixed depth $L$ and a
beam budget $W_t$ at each level $t$. An inventory trie restricts
each extension to tokens in $\mathcal{V}_t$ that lead to a stored
SID. Two-level retrieval can stop at a valid prefix.

\noindent\textbf{Stateless suffix replay to reduce decoding-state memory.}
All beams share the keys and values (KV) computed for $x_u$ in
full-attention layers. In a Gated DeltaNet layer~\cite{yang2025gateddelta},
however, each new token updates a recurrent state matrix. As the
paths diverge, storing a separate matrix for each beam makes
recurrent-state memory grow linearly with beam width.
OneLA~\cite{yang2026onela} shares the initial matrix across beams
and stores compact records of subsequent updates. It replays these
records to compute the state projections needed at the next step.

GRBeam reconstructs the needed projections from the request's
prefill state and the surviving SID tokens. The SID depth determines the replay cost.
Processing $x_u$ once (prefill) predicts the first
token. For two-token prefix retrieval, we then read the first
token to predict the second, completing retrieval without
reprocessing any tokens. For a full three-token SID, we can
predict the third token by reading the first two together from
the same prefill state. Only the first token is processed twice.

We exploit this short decoding horizon in \textbf{GRBeam} through
\emph{stateless suffix replay}. We retain one read-only prefill state
$C_u^{(0)}$ per request, including the prefix KV tensors, recurrent matrices, and
convolution states. After generating $t$ of the $L\in\{2,3\}$ tokens,
we replay the entire SID suffix of each surviving beam $b$ from
$C_u^{(0)}$ to obtain the next-token logits
\begin{equation}
\boldsymbol{\ell}_{u,b}^{(t+1)}
= F_\theta\!\left(s_{u,b,1:t};C_u^{(0)}\right),
\qquad 1\leq t<L.
\label{eq:grbeam_replay}
\end{equation}
Beam selection tracks token histories and cumulative scores.
No beam-specific layer states or transition records persist
across decoding steps. When a parent survives through several children, GRBeam gathers
its token history for each child. The prefill state stays in place,
so beam selection never copies or reorders recurrent matrices.
For two-level SIDs, this design uses 30--44\% less peak device
memory than the evaluated OneLA configuration across five model
sizes, with a throughput reduction of at most 1.2\%
(Figure~\ref{fig:h200-sid3-scaling}).

For a batch of $B$ requests with $W$ active beams each, a Gated DeltaNet
layer with $H_v$ value heads and a $d_k\times d_v$ state per head
thus requires $\mathcal{O}(BH_vd_kd_v)$ persistent recurrent storage,
compared with $\mathcal{O}(BWH_vd_kd_v)$ when each beam retains a
full state. Suffix activations and logits still scale with beam width.
At fixed $W$, replay and incremental decoding both require $L-1$
forward passes after prefill. Replaying each beam independently
processes $BWL(L-1)/2$ suffix-token positions, compared with
$BW(L-1)$ for incremental decoding. The quadratic growth in $L$
makes replay costly for longer outputs. For three-token SIDs,
beams that share the first token can also share its recomputation.

\noindent\textbf{Efficient execution through computation sharing.}
Consider two surviving paths $(a,b_1)$ and $(a,b_2)$ for the same
user. The hidden state at $a$ depends only on $x_u$ and $a$,
so it is identical on both paths at every layer.
When predicting the third SID token, GRBeam groups beams by
their first token and computes the projections and FFN
output for $a$ once per group. If the $W$ surviving paths have
$P$ distinct first tokens, these operations process $P+W$ token
positions per request during this pass, compared with $2W$ for
independent replay.

In each Gated DeltaNet layer, sibling beams also share the
recurrent state computed at $a$. We discard this state as soon as
the layer finishes processing the children. At the last token of
each replay window, no subsequent token needs the updated matrix.
We therefore compute the output directly from the previous state
and the current token's rank-one update, without forming the updated
matrix. Writing the decayed state as $\bar S_t$, the update as
$k_t\delta_t^\top$, and the query as $q_t$, the kernel evaluates
$\bar S_t^\top q_t+\delta_t(k_t^\top q_t)$ directly.
Only the scalar $k_t^\top q_t$ is needed to scale $\delta_t$.
Earlier positions still update the state used by their successors. For a single-token window, this is the zero-history case
of OneLA's projection replay~\cite{yang2026onela} (see
Appendix~\ref{app:grbeam_recurrent} for the derivation).

Even beams with different first tokens share the same user context.
Reading $C_u^{(0)}$ independently for each beam would repeatedly
transfer the same data from GPU memory. In Gated DeltaNet layers,
we load each block of the prefill matrix once per group of beams
and reuse the convolution history from the same request. In
full-attention layers, we tile queries across beams so they can
reuse the same blocks of prefix keys and values. Following
\href{https://arxiv.org/abs/2402.05099}{Hydragen}, we compute
attention over the shared context and the causal SID suffix
separately with FlashAttention~\cite{dao2024flashattention2}
and combine the outputs using their softmax normalizers
(Appendix~\ref{app:grbeam_attention}).

\par\medskip
\noindent\textbf{Scoring across beams.}
At each level, we add each token's log probability to its parent's
cumulative score, mask invalid extensions with $-\infty$, and
select the top paths jointly across parents. We normalize before
masking. Renormalizing over each parent's legal children can
change the relative scores of paths from different parents.
To reduce the cost of scoring candidate extensions, our production
system uses an SID-only output head during decoding. It retains
only the projection rows for $\bigcup_\ell\mathcal{V}_\ell$.
For parent context $c$, this adds
$-\log P_{\mathrm{full}}(\mathcal V_{\mathrm{SID}}\mid c)$
to every retained log probability, where
$\mathcal V_{\mathrm{SID}}=\bigcup_\ell\mathcal V_\ell$. This shift cancels
within a sibling group but can change which parents survive.
The public adapter normalizes over its configured vocabulary.
The conditional benchmark normalizes over the current SID level.
These scoring choices are separate from the replay algorithm.
A tensorized inventory trie supplies validity masks and, at nonterminal
levels, successor nodes through batched lookups~\cite{su2026static,anandakumar2026flashtrie}.
Each batch uses one inventory snapshot throughout decoding.
Appendix~\ref{app:grbeam_scoring} details the scoring rules
and inventory updates.

\section{Experiments}
\label{sec:experiments}

We evaluate KAD from three perspectives: domain adaptation and capability retention with WideTuning, personalized retrieval with InterGate-based user profile fusion, and wide-beam inference efficiency with GRBeam. We then assess the full system's business impact through an online A/B test.

\subsection{Effects of Continued Pretraining}

We first ask whether WideTuning can ground item SIDs while preserving general capabilities. We then test whether continued pretraining improves personalized retrieval after supervised fine-tuning (SFT).

Domain tasks account for 84.13\% of expected sample draws and general-language rehearsal for 15.87\% (Appendix~\ref{app:cpt-mixture}). OpenOneRec reports a 62.34\% general-domain sampling weight in Stage~2~\cite{zhou2025openonerec}. Compute shares also depend on sequence length and per-token cost.

We evaluate the text-to-SID direction of the item grounding objective in Equation~\ref{eq:sid_alignment}. Given a video's title, the model predicts that video's SID using trie-constrained beam search with a width of 128. L1 Hit@128 is the fraction of titles for which at least one candidate matches the first token of the reference SID. L1-2 Hit@128 requires the same candidate to match the first two tokens in order. Table~\ref{tab:adaptation_retention} reports these scores alongside five general-capability benchmarks from the archived Kadllm release.

\begin{table}[!ht]
\centering
\caption{\textbf{Title-to-SID prediction and general capabilities.}
Scores use a 0--1 scale. Base is the original Qwen3.5-0.8B
checkpoint. Ours denotes WideTuning. Backbone counts (millions) exclude
token embeddings, the output head, and the vision encoder. Counts use
reference configurations: WideTuning adds 64 FFN channels in 17 layers,
and LoRA targets all three FFN projections in 24 layers and all four
attention projections in the six full-attention layers.}
\label{tab:adaptation_retention}
\small
\setlength{\tabcolsep}{3pt}
\begin{tabular*}{\columnwidth}{@{\extracolsep{\fill}}lrrrr@{}}
\toprule
& \multicolumn{2}{c}{\textbf{Backbone params (M)}} & \multicolumn{2}{c}{\textbf{Hit@128}}\\
\cmidrule(lr){2-3}\cmidrule(l){4-5}
\textbf{Method} & \textbf{Added} & \textbf{Trainable} & \textbf{L1} & \textbf{L1-2}\\
\midrule
LoRA ($r=32$) & 12.78 & 12.78 & .349 & .075\\
LoRA ($r=64$) & 25.56 & 25.56 & .380 & .101\\
Full fine-tuning & 0 & 498.11 & .435 & .117\\
\textbf{WideTuning} & 3.34 & 3.34 & \textbf{.506} & \textbf{.174}\\
\end{tabular*}\par
\begin{tabular*}{\columnwidth}{@{\extracolsep{\fill}}lrrr@{}}
\midrule
\textbf{General capability} & \textbf{Base} & \textbf{LoRA ($\boldsymbol{r=32}$)} & \textbf{Ours}\\
\midrule
MMLU & .482 & .439 & .484\\
C-Eval valid & .494 & .408 & .451\\
HellaSwag & .389 & .371 & .393\\
WinoGrande & .576 & .569 & .576\\
ARC-Challenge & .333 & .295 & .340\\
\bottomrule
\end{tabular*}
\end{table}

In the reference configurations, WideTuning
has 73.8\% fewer trainable backbone parameters than rank-32 LoRA,
reducing the theoretical optimizer-state memory for these parameters
by the same fraction at equal state precision and with the same optimizer.
WideTuning achieves .174
L1-2 Hit@128, versus .117 for full fine-tuning, .101 for
LoRA ($r=64$), and .075 for LoRA ($r=32$).
It also exceeds LoRA ($r=32$) on all five reported general
benchmarks. Relative to the original checkpoint, the changes
are $+0.2$, $-4.3$, $+0.4$, $0.0$, and $+0.7$ score points,
respectively. Thus, four scores remain close to the base
values, while C-Eval reveals some capability degradation. These
observations support an adaptation--preservation trade-off;
matched training budgets and variance estimates are not
available for a stronger controlled comparison.

\begin{table}[!htbp]
\centering
\caption{Mean layer-12 gates across examples and added channels. Prompt marks the last prompt token, $a$--$d$ the SID tokens read. Blanks indicate positions absent from the target.}
\label{tab:wt_gates}
\small
\setlength{\tabcolsep}{3pt}
\begin{tabular*}{\columnwidth}{@{\extracolsep{\fill}}lrrrrrr@{}}
\toprule
\textbf{Task} & $\boldsymbol{n}$ & \textbf{Prompt} & $\boldsymbol{a}$ & $\boldsymbol{b}$ & $\boldsymbol{c}$ & $\boldsymbol{d}$ \\
\midrule
Item text $\to$ SID & 17 & .437 & .358 & .411 & .463 & - \\
User text $\to$ SID & 16 & .477 & .376 & .414 & .434 & .463 \\
SID $\to$ item text & 18 & .472 & - & - & - & - \\
OpenOneRec general text & 35 & .007 & - & - & - & - \\
\bottomrule
\end{tabular*}
\end{table}

\noindent\textbf{When do the new channels participate?}
We inspect the sigmoid gates of the 64 added channels in layer 12.
At the final prompt token, before any answer is generated, the mean
gate ranges from .437 to .477 across the three advertising tasks but
is .007 on general text (Table~\ref{tab:wt_gates}). In both SID
generation tasks, the mean falls as the model reads the first SID
token and rises at each subsequent level. These measurements show
that gate activation depends on both the input and the position
within the SID. Appendix~\ref{app:sid_attention} examines which
earlier tokens the model attends to at those positions.

\begin{figure}[!htbp]
\centering
\includegraphics[width=.96\columnwidth]{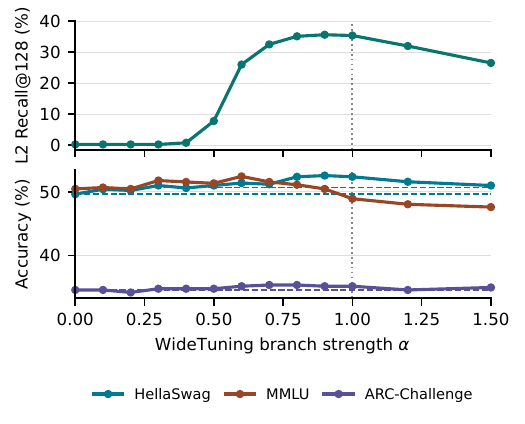}
\caption{Inference-time scaling of the WideTuning branches. Points
show measured settings. Dashed lines give the original base model's
accuracy. We score answer letters on 456 five-shot MMLU questions
and rank completions by mean token log probability on 512 questions
each for HellaSwag and ARC-Challenge.}
\label{fig:wt_strength}
\end{figure}

\noindent\textbf{How much does retrieval depend on the added channels?}
At inference, we multiply their aggregate output in each of the 17
widened layers by the same factor $\alpha$. This holds the pretrained
checkpoint fixed, including its learned SID vocabulary. On a separate
set of 384 item descriptions (192 seen and 192 unseen items), disabling
the branches ($\alpha=0$) leaves just one two-level hit. The trained setting
($\alpha=1$) recovers 136 hits. Amplifying the branches to $\alpha=1.5$
reduces this to 102 (Figure~\ref{fig:wt_strength}). Thus the branches
carry information needed for item retrieval, but a larger contribution
does not consistently improve recall. General accuracy responds
differently across benchmarks: from $\alpha=0$ to $1$, MMLU falls by
1.5 percentage points, HellaSwag rises by 2.7, and ARC-Challenge
changes by less than one point.

\begin{table}[!ht]
\centering
\caption{\textbf{Effect of pretraining supervision on personalized retrieval.}
Hit@128 is reported at three SID depths.}
\label{tab:retrieval_ablation}
\small
\setlength{\tabcolsep}{3pt}
\begin{tabular*}{\columnwidth}{@{\extracolsep{\fill}}lrrr@{}}
\toprule
\textbf{Model setting} & \textbf{L1} & \textbf{L1--2} & \textbf{Full SID}\\
\midrule
Direct SFT & .392 & .188 & .110\\
\shortstack[l]{Bidirectional SID--text\\pretraining $\rightarrow$ SFT} & .440 & .255 & .197\\
Full pretraining mixture $\rightarrow$ SFT & \textbf{.557} & \textbf{.363} & \textbf{.304}\\
\bottomrule
\end{tabular*}
\end{table}

We compare three training recipes for personalized retrieval. Direct SFT fine-tunes the base LLM on retrieval examples without an intervening stage of continued pretraining. Given user history, a hit requires one of the top 128 candidates to match the target next item's SID through the indicated depth. Within this separate experiment (Table~\ref{tab:retrieval_ablation}), full-SID Hit@128 is .110 with direct SFT, .197 with bidirectional SID--text
pretraining followed by SFT, and .304 with the full pretraining mixture
followed by SFT. The last comparison measures the combined effect of
the additional supervision, including collaborative relations and
commerce-domain knowledge.
All three SID-depth metrics improve. This study supports
staged supervision but does not isolate WideTuning or any
individual component of the pretraining mixture.

\subsection{Effectiveness of User Profile Fusion}
\label{sec:exp_user_information}

\begin{table}[!htbp]
    \centering
    \caption{\textbf{Profile fusion.} We report the mean number of text or
    soft tokens per profile, full-SID Hit@128, and single-GPU throughput.}
    \label{tab:user_information}
    \small
    \setlength{\tabcolsep}{3pt}
    \begin{tabular*}{\columnwidth}{@{\extracolsep{\fill}}lrrr@{}}
        \toprule
        \textbf{Method} & \textbf{Tokens} & \textbf{Hit@128} & \textbf{Req/s} \\
        \midrule
        w/o Long-form user profile             & 0     & .288 & \textbf{85.13} \\
        Long-form user profile text input              & 409.1 & .301 & 52.43 \\
        \midrule
        Suffix  & 4     & .315 & 73.52 \\
        Prefix                       & 4     & .320 & 74.88 \\
        Residual Fusion              & 4     & .327 & 82.95 \\
        \textbf{InterGate (Ours)}    & 4     & \textbf{.335} & 79.92 \\
        \bottomrule
    \end{tabular*}
\end{table}

\noindent\textbf{Profile compression.}
Adding the full profile improves Hit@128 over the interaction
context alone (Table~\ref{tab:user_information}), suggesting that
the profile captures preferences that recent interactions and
e-commerce text may miss. However, each profile adds an average
of 409.1 text tokens to the prompt, reducing throughput by more
than a third.
To assess whether compression preserves the retrieval gain, we
focus on Prefix and Suffix. Like the full-text baseline, both
supply the profile at the input layer. With just four soft
tokens, Prefix and Suffix improve Hit@128 over the full-text
baseline by 1.9 and 1.4 percentage points, respectively.
Both recover most of the lost throughput.

\par\medskip
\noindent\textbf{Context-adaptive fusion.}
Residual Fusion outperforms both Prefix and Suffix in Hit@128
and throughput (Table~\ref{tab:user_information}).
Prefix and Suffix~\cite{chen2026tokenfactory} place the four soft
tokens before and after the interaction context, respectively.
Residual Fusion adds their mean directly to the hidden state at
each position, giving the model access to the profile without
lengthening the input sequence.

This static update gives every candidate the same mix of profile
information. \textbf{InterGate} uses the current hidden state to
weight each soft token independently, so different SID prefixes
can emphasize different interests within the same profile
(Appendix~\ref{app:beam-gates}). This dynamic weighting raises
Hit@128 from .327 to .335 (+2.45\%) over Residual Fusion,
with a 3.65\% reduction in throughput.

\begin{table}[!htbp]
    \centering
    \caption{\textbf{Direct profile access by stage.} \cmark{} and
    \xmark{} indicate whether InterGate can access the soft tokens
    at each stage. $\Delta$ is the gain in full-SID Hit@128 over
    \xmark{}/\xmark{} in percentage points (pp).}
    \label{tab:profile-stages}
    \small
    \setlength{\tabcolsep}{3pt}
    \begin{tabular*}{\columnwidth}{@{\extracolsep{\fill}}ccrr@{}}
        \toprule
        \textbf{Context Encoding} & \textbf{SID Decoding} & \textbf{Hit@128} & \textbf{$\boldsymbol{\Delta}$ (pp)} \\
        \midrule
        \xmark & \xmark & .308 & 0.0 \\
        \xmark & \cmark & .320 & $+1.2$ \\
        \cmark & \xmark & .323 & $+1.5$ \\
        \cmark & \cmark & \textbf{.335} & $+2.7$ \\
        \bottomrule
    \end{tabular*}
\end{table}

\par\medskip
\noindent\textbf{Does SID decoding still benefit from direct profile access?}
To isolate the benefit of direct profile access at each stage,
we independently vary InterGate's access to the soft tokens as
the model reads the interaction context (\emph{context encoding})
and generates the SID (\emph{SID decoding})
(Table~\ref{tab:profile-stages}).
Even when the model uses the profile during encoding, letting it
consult the profile again during decoding raises full-SID Hit@128
from .323 to .335 (+1.2~pp). One possible explanation is that
all candidates share the encoded context, but their SID prefixes
may reflect different user interests. Direct access lets InterGate
reweight the same soft tokens as these prefixes diverge.

\subsection{Serving Efficiency}

\begin{figure}[!htbp]
\centering\includegraphics[width=\columnwidth]{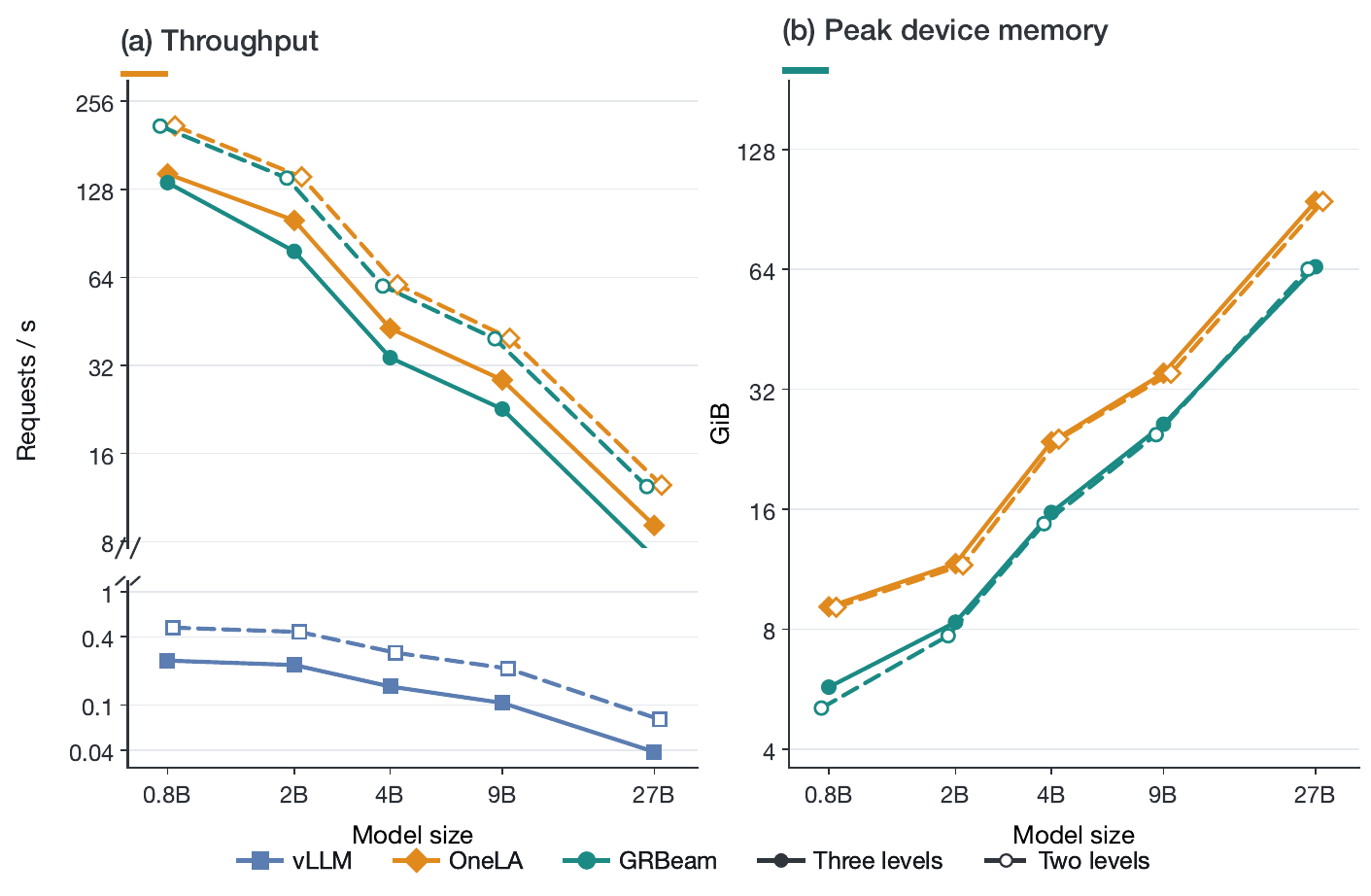}
\caption{Two- and three-level conditional SID on one GPU. The throughput axis skips 1--8 requests/s. The triangle labels the GRBeam point in that interval. GRBeam and OneLA memory curves show device peaks sampled every 10\,ms.}
\Description{Throughput and peak device memory across five model sizes. Solid lines denote three levels and dashed lines denote two.}
\label{fig:h200-sid3-scaling}
\end{figure}

\noindent\textbf{Single-GPU scaling.}
Figure~\ref{fig:h200-sid3-scaling} compares end-to-end throughput and device memory for two- and three-level SID decoding across five Qwen3.5 sizes. Each batch contains 32 synthetic prompts of 500 tokens each and uses 256 beams per request. Each SID level has 4,096 classes. After normalization over a level, each parent admits 1,024 children. All engines return a ranked list of 256 legal SIDs and scores per request. vLLM uses its native beam driver with a conditional-score processor and cold cross-call prefix caches.

\noindent\textbf{Memory savings at near-OneLA throughput.}
For two-level SIDs across all five sizes, GRBeam uses 30--44\% less peak
device memory than the evaluated OneLA configuration, with at most
1.2\% lower throughput. At 27B, the two engines serve 12.33 and 12.47
requests/s using 64.1 and 94.7 GiB, respectively. At 0.8B the trade-off
also holds for three-level SIDs: GRBeam uses 5.73 versus 9.11 GiB
(37\% less) and serves 134.8 versus 144.3 requests/s (6.6\% lower).

Three-level decoding adds a second post-prefill forward. Sharing the first SID token across sibling beams reduces the second decode from 100.4 to 83.2 ms on the 0.8B workload in Figure~\ref{fig:h200-sid3-scaling}. Across ten independent single-GPU trials on five GPUs (24 timed batches per engine per trial), GRBeam averages 236.8 ms end to end versus 220.6 ms for OneLA, a 7.3\% latency premium with 46.7\% less peak memory occupied by active allocations (3.76 versus 7.06 GiB); Figure~\ref{fig:h200-sid3-scaling} reports sampled whole-device peaks. On all 31 distinct test batches, the optimized and original versions of GRBeam return identical ranked candidates and scores.

\begin{table}[!htbp]
\centering\small
\caption{Cumulative system configurations on one GPU. Qwen3.5-0.8B, three-level SID, 32 requests, 256 beams. Prompt lengths span 400--600 tokens in one batch.}
\label{tab:h200-sid3-abl}
    \setlength{\tabcolsep}{3pt}
\begin{tabular*}{\columnwidth}{@{\extracolsep{\fill}}lrrr@{}}\toprule
\textbf{Configuration} & \textbf{Batch ms} & \textbf{Req/s} & \textbf{GiB} \\\midrule
vLLM native beam & 130,982.0 & 0.24 & 59.04 \\
+ Prefix sharing & 366.2 & 87.39 & 42.30 \\
+ Stateless decoding & 392.2 & 81.59 & 6.30 \\
+ SID-only head & 381.9 & 83.80 & 5.57 \\
+ Beam-axis Query Tiling & 334.7 & 95.61 & 5.57 \\
\bottomrule\end{tabular*}\end{table}

\par\medskip
\noindent\textbf{Cumulative ablation.}
Table~\ref{tab:h200-sid3-abl} traces the throughput and memory trade-off on the 0.8B three-level workload with mixed prompt lengths. Switching from native vLLM to a custom beam driver with prefix sharing raises throughput from 0.24 to 87.39 requests/s. This comparison includes both changes. Stateless decoding then reduces peak device memory from 42.30 to 6.30 GiB, while batch latency rises from 366.2 to 392.2 ms. Restricting the output head to the current SID level lowers the peak to 5.57 GiB. At that same peak, tiling attention queries across beams reduces latency from 381.9 to 334.7 ms and raises throughput to 95.61 requests/s.

\subsection{Online A/B Test}
\label{sec:online_ab}

We conduct a multi-week online A/B test using 10\% of
traffic (approximately 40+ million users) in Kuaishou's e-commerce advertising scenarios.
As shown in Table~\ref{tab:online_segments}, KAD improves
overall revenue and order-payment rate by \textbf{2.23\%}
and \textbf{2.68\%}, respectively, over the control.
Both metrics improve across all activity segments,
with larger relative gains among less-active users,
suggesting stronger benefits for the activity-defined
mid- and long-tail population. Following the evaluation,
KAD has been fully deployed to serve all traffic in these scenarios.

\begin{table}[!htbp]
\centering\small
\caption{Online A/B test: relative lifts in revenue and
order-payment rate in e-commerce advertising.
Overall and segment-level results are compared with
their respective controls.}
\label{tab:online_segments}
\setlength{\tabcolsep}{3pt}
\begin{tabular*}{\columnwidth}{@{\extracolsep{\fill}}lrr@{}}
\toprule
\textbf{User segment} & \textbf{\shortstack{Revenue\\Lift}}
                     & \textbf{\shortstack{Order-Pay\\Rate Lift}} \\
\midrule
Overall & $+2.23\%$ & $+2.68\%$ \\
\midrule
Low-activity users & $+3.18\%$ & $+4.71\%$ \\
Medium-activity users & $+1.96\%$ & $+2.82\%$\\
High-activity users & $+0.83\%$ & $+1.57\%$ \\
\bottomrule
\end{tabular*}
\end{table}

\section{Conclusion}

We present \textbf{KAD}, a framework adapting pretrained LLMs to industrial generative retrieval. KAD integrates WideTuning for domain and SID adaptation, InterGate for fusion of user-profile soft tokens, and GRBeam for memory-efficient wide-beam generation, addressing knowledge adaptation, personalized conditioning, and inference efficiency. In an online A/B test at Kuaishou, KAD delivers a \textbf{2.23\%} revenue lift in e-commerce advertising and now serves over 400 million users daily. These results support co-designing adaptation, user conditioning, and inference for production-scale LLM-based retrieval.

\newpage

\bibliographystyle{ACM-Reference-Format}
\bibliography{references}

@misc{rajput2023generative,
 title={Recommender Systems with Generative Retrieval},
 author={Rajput, Shashank and Mehta, Nikhil and Singh, Anima and Keshavan, Raghunandan H. and Vu, Trung and Heldt, Lukasz and Hong, Lichan and Tay, Yi and Tran, Vinh Q. and Samost, Jonah and Kula, Maciej and Chi, Ed H. and Sathiamoorthy, Maheswaran},
 year={2023}, eprint={2305.05065}, archivePrefix={arXiv},
 doi={10.48550/arXiv.2305.05065}, url={https://arxiv.org/abs/2305.05065}
}

@misc{hu2021lora,
 title={{LoRA}: Low-Rank Adaptation of Large Language Models},
 author={Hu, Edward J. and Shen, Yelong and Wallis, Phillip and Allen-Zhu, Zeyuan and Li, Yuanzhi and Wang, Shean and Wang, Lu and Chen, Weizhu},
 year={2021}, eprint={2106.09685}, archivePrefix={arXiv},
 doi={10.48550/arXiv.2106.09685}, url={https://arxiv.org/abs/2106.09685}
}

@misc{meng2022locating,
 title={Locating and Editing Factual Associations in {GPT}},
 author={Meng, Kevin and Bau, David and Andonian, Alex and Belinkov, Yonatan},
 year={2022}, eprint={2202.05262}, archivePrefix={arXiv},
 doi={10.48550/arXiv.2202.05262}, url={https://arxiv.org/abs/2202.05262}
}

@misc{shazeer2020glu,
 title={{GLU} Variants Improve Transformer},
 author={Shazeer, Noam}, year={2020}, eprint={2002.05202}, archivePrefix={arXiv},
 doi={10.48550/arXiv.2002.05202}, url={https://arxiv.org/abs/2002.05202}
}

@inproceedings{su2026static,
  title = {Vectorizing the Trie: Efficient Constrained Decoding for {LLM}-based Generative Retrieval on Accelerators},
  author = {Su, Zhengyang and Katsman, Isay and Wang, Yueqi and He, Ruining and Heldt, Lukasz and Keshavan, Raghunandan and Wang, Shao-Chuan and Yi, Xinyang and Gao, Mingyan and Dalal, Onkar and Hong, Lichan and Chi, Ed H. and Han, Ningren},
  booktitle = {Proceedings of the 32nd ACM SIGKDD Conference on Knowledge Discovery and Data Mining V.2},
  pages = {8009--8020},
  year = {2026},
  doi = {10.1145/3770855.3818506},
  url = {https://arxiv.org/abs/2602.22647}
}

@inproceedings{anandakumar2026flashtrie,
  title = {{FlashTrie}: A {GPU}-Accelerated Constrained Beam Search for Generative Retrieval},
  author = {Anandakumar, Dakshitha B and Mukkara, Anurag and Hu, Wenxiang and Mohankumar, Akash Kumar and Chen, Jiusheng and Lou, Qiang and Jiao, Jian and Ye, Ting},
  booktitle = {Proceedings of the 2026 Conference on Empirical Methods in Natural Language Processing: Industry Track},
  pages = {2662--2683},
  year = {2026},
  publisher = {Association for Computational Linguistics},
  address = {Budapest, Hungary},
  doi = {10.18653/2026.emnlp-industry.157},
  url = {https://aclanthology.org/2026.emnlp-industry.157/}
}

@article{fofadiya2026routingtrie,
  title = {{RoutingTrie}: Metadata Routing for Constrained Generative Retrieval},
  author = {Fofadiya, Darshan and Liu, Yang and Sun, Shuying and Park, Kyumin and Kangaspunta, Juhana},
  journal = {arXiv preprint arXiv:2611.11016},
  year = {2026},
  url = {https://arxiv.org/abs/2611.11016}
}

@article{pun2026optimize,
  title = {Optimize the Cob, Then the Kernel: Optimizing Beam Search for Generative Recommendation Inference},
  author = {Pun, Shing Wai and Wu, Kai and Xia, Pengfei and Zang, Hui and Guo, Wei and Liu, Yong},
  journal = {arXiv preprint arXiv:2611.23339},
  year = {2026},
  url = {https://arxiv.org/abs/2611.23339}
}

@article{yang2026rgd,
  title = {Reward Guided Decoding for Generative Recommendation},
  author = {Yang, Ruochen and Huang, Yusheng and Zheng, Youfeng and Wen, Shuang and Chen, Liangliang and Xu, Pengbo and Zhang, Xiaoyu and Wang, Shijun and Yang, Shuang and Liu, Zhaojie and Hu, Lantao and Ou, Wenwu and Sheng, Jiawei and Liu, Tingwen},
  journal = {arXiv preprint arXiv:2607.25344},
  year = {2026},
  url = {https://arxiv.org/abs/2607.25344}
}

@article{yang2026onela,
  title = {{OneLA}: Scaling Linear-Attention Decoding to Large Beams in Generative Recommendation},
  author = {Yang, Xiangrui and Peng, Cheng and Zhao, Yunfeng and Zeng, Liang and Hu, Ao and Yang, Jiawei and Wang, Shengzhe and Lv, Jingshan and Liang, Xiao and Yang, Chen and Liu, Jiaqiang and Qiu, Yiming},
  journal = {arXiv preprint arXiv:2609.12399},
  year = {2026},
  eprint = {2609.12399},
  archivePrefix = {arXiv},
  primaryClass = {cs.AI},
  doi = {10.48550/arXiv.2609.12399},
  url = {https://arxiv.org/abs/2609.12399}
}

@inproceedings{yang2025gateddelta,
  title = {Gated Delta Networks: Improving {Mamba2} with Delta Rule},
  author = {Yang, Songlin and Kautz, Jan and Hatamizadeh, Ali},
  booktitle = {International Conference on Learning Representations},
  year = {2025},
  url = {https://proceedings.iclr.cc/paper_files/paper/2025/hash/4904fad153f6434a7bcf04465d4be2cc-Abstract-Conference.html}
}

@inproceedings{dao2024flashattention2,
  title = {{FlashAttention-2}: Faster Attention with Better Parallelism and Work Partitioning},
  author = {Dao, Tri},
  booktitle = {International Conference on Learning Representations},
  year = {2024},
  url = {https://proceedings.iclr.cc/paper_files/paper/2024/hash/98ed250b203d1ac6b24bbcf263e3d4a7-Abstract-Conference.html}
}

@inproceedings{he2025plum,
  title = {{PLUM}: Adapting Pre-trained Language Models for Industrial-scale Generative Recommendations},
  author = {He, Ruining and Heldt, Lukasz and Hong, Lichan and Keshavan, Raghunandan H. and Mao, Shifan and Mehta, Nikhil and Su, Zhengyang and Tsai, Alicia and Wang, Yueqi and Wang, Shao-Chuan and Yi, Xinyang and Baugher, Lexi and Cakici, Baykal and Chi, Ed H. and Goodrow, Cristos and Han, Ningren and Ma, He and Rosales, R{\'o}mer and Van Soest, Abby and Tandon, Devansh and Wu, Su-Lin and Yang, Weilong and Zheng, Yilin},
  booktitle = {Proceedings of the ACM Web Conference 2026},
  pages = {8093--8104},
  year = {2026},
  publisher = {Association for Computing Machinery},
  doi = {10.1145/3774904.3792802},
  url = {https://doi.org/10.1145/3774904.3792802}
}

@inproceedings{chen2026gti,
  title = {Grounded Token Initialization for New Vocabulary in {LM}s for Generative Recommendation},
  author = {Chen, Daiwei and Fu, Zhoutong and Jiang, Chengming and Zhang, Haichao and Zhou, Ran and Wang, Tan and Yao, Chunnan and Li, Guoyao and Cai, Rui and Cao, Yihan and Jiang, Ruijie and Borisyuk, Fedor and Shen, Jianqiang and Wu, Jingwei and Vinayak, Ramya Korlakai},
  booktitle = {Proceedings of the 2026 Conference on Empirical Methods in Natural Language Processing},
  pages = {39629--39644},
  year = {2026},
  month = oct,
  publisher = {Association for Computational Linguistics},
  address = {Budapest, Hungary},
  url = {https://aclanthology.org/2026.emnlp-main.1737/}
}

@inproceedings{shirkavand2026catalognative,
  title = {Catalog-Native {LLM}: Speaking Item-{ID} Dialect with Less Entanglement for Recommendation},
  author = {Shirkavand, Reza and Wei, Xiaokai and Wang, Chen and Hui, Zheng and Huang, Heng and Gong, Michelle},
  booktitle = {International Conference on Learning Representations},
  year = {2026},
  url = {https://openreview.net/forum?id=ia9vDh0Ltn}
}

@inproceedings{geva2021ffnmemories,
  title = {Transformer Feed-Forward Layers Are Key-Value Memories},
  author = {Geva, Mor and Schuster, Roei and Berant, Jonathan and Levy, Omer},
  booktitle = {Proceedings of the 2021 Conference on Empirical Methods in Natural Language Processing},
  pages = {5484--5495},
  year = {2021},
  month = nov,
  publisher = {Association for Computational Linguistics},
  address = {Online and Punta Cana, Dominican Republic},
  doi = {10.18653/v1/2021.emnlp-main.446},
  url = {https://aclanthology.org/2021.emnlp-main.446/}
}

@article{zhang2026cortex,
  title = {{Cortex}: Consolidating Context into Parametric Memory},
  author = {Zhang, Jintian and He, Feng and Liang, Xinnian and Xu, Ziwen and Xu, Haoming and Huang, Haojing and Wu, Shuangzhi and Zhang, Ningyu},
  journal = {arXiv preprint arXiv:2610.20399},
  year = {2026},
  eprint = {2610.20399},
  archivePrefix = {arXiv},
  primaryClass = {cs.CL},
  doi = {10.48550/arXiv.2610.20399},
  url = {https://arxiv.org/abs/2610.20399}
}

@article{chen2024hllm,
  title         = {{HLLM}: Enhancing Sequential Recommendations via Hierarchical Large Language Models for Item and User Modeling},
  author        = {Junyi Chen and Lu Chi and Bingyue Peng and
                  Zehuan Yuan},
  journal       = {arXiv preprint arXiv:2409.12740},
  year          = {2024},
  doi           = {10.48550/arXiv.2409.12740},
  url           = {https://arxiv.org/abs/2409.12740},
}

@inproceedings{liu2026onerecthink,
  title         = {{OneRec-Think}: In-Text Reasoning for Generative Recommendation},
  author        = {Zhanyu Liu and Shiyao Wang and Xingmei Wang and
                  Rongzhou Zhang and Jiaxin Deng and Honghui Bao and
                  Jinghao Zhang and Wuchao Li and Pengfei Zheng and
                  Xiangyu Wu and Yifei Hu and Qigen Hu and
                  Xinchen Luo and Lejian Ren and Zixing Zhang and
                  Qianqian Wang and Kuo Cai and Yunfan Wu and
                  Hongtao Cheng and Zexuan Cheng and Lu Ren and
                  Huanjie Wang and Yi Su and Ruiming Tang and
                  Kun Gai and Guorui Zhou},
  booktitle     = {Proceedings of the 64th Annual Meeting of the Association for Computational Linguistics (Volume 1: Long Papers)},
  year          = {2026},
  pages         = {2664--2681},
  publisher     = {Association for Computational Linguistics},
  doi           = {10.18653/v1/2026.acl-long.123},
  url           = {https://aclanthology.org/2026.acl-long.123/},
}

@misc{onerecteam2026onereason,
  title         = {{OneReason} Technical Report},
  author        = {{OneRec Team} and Biao Yang and Boyang Ding and
                  Chenglong Chu and Dunju Zang and Fei Pan and
                  Han Li and Hao Jiang and Honghui Bao and
                  Huanjie Wang and Jian Liang and Jiangxia Cao and
                  Jiao Ou and Jiaxin Deng and Jinghao Zhang and
                  Kun Gai and Lu Ren and Peiru Du and
                  Pengfei Zheng and Rongzhou Zhang and Ruiming Tang and
                  Shiyao Wang and Siyang Mao and Siyuan Lou and
                  Teng Shi and Wei Yuan and Wenlong Xu and
                  Xingchen Liu and Xingmei Wang and Xinqi Jin and
                  Yan Sun and Yan Wang and Yifei Hu and
                  Yingzhi He and Yufei Ye and Yuhao Wang and
                  Yunhao Zhou and Yuqin Dai and Zhao Liu and
                  Zhipeng Wei and Zhixin Ling and Ziming Li and
                  Zixing Zhang and Ziyuan Liu and An Zhang and
                  Changxin Lao and Chaoyi Ma and Chengru Song and
                  Defu Lian and Fan Yang and Guowang Zhang and
                  Hao Peng and Jiayao Shen and Jie Chen and
                  Jun Xu and Junmin Chen and Kun Zhang and
                  Kuo Cai and Mingxing Wen and Minmao Wang and
                  Minxuan Lv and Qi Zhang and Qiang Luo and
                  Sheng Yu and Shijie Li and Shijie Yi and
                  Shuang Yang and Shugui Liu and Shuni Chen and
                  Tinghai Zhang and Tingting Gao and Xiang Wang and
                  Xiangyu Wu and Xiangyu Zhao and Xiao Lv and
                  Xiaoyou Zhou and Xuming Wang and Yong Du and
                  Zejian Zhang and Zhaojie Liu and Zhiyang Zhang and
                  Zhuang Zhuang and Ziqi Wang and Ziyi Zhao},
  year          = {2026},
  eprint        = {2606.06260},
  archivePrefix = {arXiv},
  primaryClass  = {cs.IR},
  doi           = {10.48550/arXiv.2606.06260},
  url           = {https://arxiv.org/abs/2606.06260},
}

@misc{zhou2025openonerec,
  title         = {{OpenOneRec} Technical Report},
  author        = {Guorui Zhou and Honghui Bao and Jiaming Huang and
                  Jiaxin Deng and Jinghao Zhang and Junda She and
                  Kuo Cai and Lejian Ren and Lu Ren and
                  Qiang Luo and Qianqian Wang and Qigen Hu and
                  Rongzhou Zhang and Ruiming Tang and Shiyao Wang and
                  Wuchao Li and Xiangyu Wu and Xinchen Luo and
                  Xingmei Wang and Yifei Hu and Yunfan Wu and
                  Zhanyu Liu and Zhiyang Zhang and Zixing Zhang and
                  Bo Chen and Bin Wen and Chaoyi Ma and
                  Chengru Song and Chenglong Chu and Defu Lian and
                  Fan Yang and Feng Jiang and Hongtao Cheng and
                  Huanjie Wang and Kun Gai and Pengfei Zheng and
                  Qiang Wang and Rui Huang and Siyang Mao and
                  Tingting Gao and Wei Yuan and Yan Wang and
                  Yang Zhou and Yi Su and Zexuan Cheng and
                  Zhixin Ling and Ziming Li},
  year          = {2025},
  eprint        = {2512.24762},
  archivePrefix = {arXiv},
  primaryClass  = {cs.IR},
  doi           = {10.48550/arXiv.2512.24762},
  url           = {https://arxiv.org/abs/2512.24762},
}

@inproceedings{chen2026tokenfactory,
  title         = {{Token Factory}: Efficiently Integrating Diverse Signals into Large Recommendation Models},
  author        = {Xilun Chen and Shao-Chuan Wang and Baykal Cakici and
                  Lukasz Heldt and Lichan Hong and Raghu Keshavan and
                  Aniruddh Nath and Li Wei and Xinyang Yi},
  booktitle     = {Proceedings of the 20th ACM Conference on Recommender Systems},
  series        = {RecSys '26},
  year          = {2026},
  publisher     = {Association for Computing Machinery},
  doi           = {10.1145/3773078.3831865},
  url           = {https://doi.org/10.1145/3773078.3831865},
}

@misc{xue2026gr4ad,
      title={Generative Recommendation for Large-Scale Advertising},
      author={Ben Xue and Dan Liu and Lixiang Wang and Mingjie Sun and Peng Wang and Pengfei Zhang and Shaoyun Shi and Tianyu Xu and Yunhao Sha and Zhiqiang Liu and Bo Kong and Bo Wang and Hang Yang and Jieting Xue and Junhao Wang and Shengyu Wang and Shuping Hui and Wencai Ye and Xiao Lin and Yongzhi Li and Yuhang Chen and Zhihui Yin and Quan Chen and Shiyang Wen and Wenjin Wu and Han Li and Guorui Zhou and Changcheng Li and Peng Jiang and Kun Gai},
      year={2026},
      eprint={2602.22732},
      archivePrefix={arXiv},
      primaryClass={cs.IR},
      url={https://arxiv.org/abs/2602.22732},
}

@misc{zheng2024lcrec,
      title={Adapting Large Language Models by Integrating Collaborative Semantics for Recommendation},
      author={Bowen Zheng and Yupeng Hou and Hongyu Lu and Yu Chen and Wayne Xin Zhao and Ming Chen and Ji-Rong Wen},
      year={2024},
      eprint={2311.09049},
      archivePrefix={arXiv},
      primaryClass={cs.IR},
      url={https://arxiv.org/abs/2311.09049},
}

@article{li2025leadre,
  title = {{LEADRE}: Multi-Faceted Knowledge Enhanced {LLM}
           Empowered Display Advertisement Recommender System},
  author = {Li, Fengxin and Li, Yi and Liu, Yue and Zhou, Chao
            and Wang, Yuan and Deng, Xiaoxiang and Xue, Wei
            and Liu, Dapeng and Xiao, Lei and Gu, Haijie
            and Jiang, Jie and Liu, Hongyan and Qin, Biao
            and He, Jun},
  journal = {Proceedings of the VLDB Endowment},
  volume = {18},
  number = {12},
  pages = {4763--4776},
  year = {2025},
  publisher = {VLDB Endowment},
  doi = {10.14778/3750601.3750602},
  url = {https://doi.org/10.14778/3750601.3750602}
}

@inproceedings{bao2023tallrec,
  title     = {{TALLRec}: An Effective and Efficient Tuning
               Framework to Align Large Language Model
               with Recommendation},
  author    = {Bao, Keqin and Zhang, Jizhi and Zhang, Yang
               and Wang, Wenjie and Feng, Fuli and He, Xiangnan},
  booktitle = {Proceedings of the 17th ACM Conference
               on Recommender Systems},
  pages     = {1007--1014},
  year      = {2023},
  doi       = {10.1145/3604915.3608857}
}

@inproceedings{lin2024rella,
  title     = {{ReLLa}: Retrieval-enhanced Large Language
               Models for Lifelong Sequential Behavior
               Comprehension in Recommendation},
  author    = {Lin, Jianghao and Shan, Rong and Zhu, Chenxu
               and Du, Kounianhua and Chen, Bo and Quan, Shigang
               and Tang, Ruiming and Yu, Yong and Zhang, Weinan},
  booktitle = {Proceedings of the ACM Web Conference 2024},
  pages     = {3497--3508},
  year      = {2024},
  doi       = {10.1145/3589334.3645467}
}

@inproceedings{zheng2024llmtrsr,
  title     = {Harnessing Large Language Models
               for Text-Rich Sequential Recommendation},
  author    = {Zheng, Zhi and Chao, Wenshuo and Qiu, Zhaopeng
               and Zhu, Hengshu and Xiong, Hui},
  booktitle = {Proceedings of the ACM Web Conference 2024},
  pages     = {3207--3216},
  year      = {2024},
  doi       = {10.1145/3589334.3645358}
}

@inproceedings{liao2024llara,
  title     = {{LLaRA}: Large Language-Recommendation Assistant},
  author    = {Liao, Jiayi and Li, Sihang and Yang, Zhengyi
               and Wu, Jiancan and Yuan, Yancheng
               and Wang, Xiang and He, Xiangnan},
  booktitle = {Proceedings of the 47th International ACM SIGIR
               Conference on Research and Development
               in Information Retrieval},
  pages     = {1785--1795},
  year      = {2024},
  doi       = {10.1145/3626772.3657690}
}

@article{shan2025rellax,
  title   = {Full-Stack Optimized Large Language Models
             for Lifelong Sequential Behavior Comprehension
             in Recommendation},
  author  = {Shan, Rong and Zhu, Jiachen and Lin, Jianghao
             and Zhu, Chenxu and Chen, Bo and Tang, Ruiming
             and Yu, Yong and Zhang, Weinan},
  journal = {arXiv preprint arXiv:2501.13344},
  year    = {2025},
  url     = {https://arxiv.org/abs/2501.13344}
}

@inproceedings{kwon2023pagedattention,
  title     = {Efficient Memory Management for Large Language
               Model Serving with {PagedAttention}},
  author    = {Kwon, Woosuk and Li, Zhuohan and Zhuang, Siyuan
               and Sheng, Ying and Zheng, Lianmin and Yu, Cody Hao
               and Gonzalez, Joseph E. and Zhang, Hao and Stoica, Ion},
  booktitle = {Proceedings of the 29th Symposium on
               Operating Systems Principles},
  pages     = {611--626},
  year      = {2023},
  publisher = {ACM},
  doi       = {10.1145/3600006.3613165}
}

@inproceedings{ramos2024userprofiles,
  title     = {Transparent and Scrutable Recommendations
               Using Natural Language User Profiles},
  author    = {Ramos, Jerome and Rahmani, Hossein A.
               and Wang, Xi and Fu, Xiao and Lipani, Aldo},
  booktitle = {Proceedings of the 62nd Annual Meeting of
               the Association for Computational Linguistics
               (Volume 1: Long Papers)},
  pages     = {13971--13984},
  year      = {2024},
  publisher = {Association for Computational Linguistics},
  doi       = {10.18653/v1/2024.acl-long.753}
}

@inproceedings{wu2024llamapro,
  title     = {{LLaMA Pro}: Progressive {LLaMA}
               with Block Expansion},
  author    = {Wu, Chengyue and Gan, Yukang and Ge, Yixiao
               and Lu, Zeyu and Wang, Jiahao and Feng, Ye
               and Shan, Ying and Luo, Ping},
  booktitle = {Proceedings of the 62nd Annual Meeting of
               the Association for Computational Linguistics
               (Volume 1: Long Papers)},
  pages     = {6518--6537},
  year      = {2024},
  publisher = {Association for Computational Linguistics},
  doi       = {10.18653/v1/2024.acl-long.352}
}

@inproceedings{ge2024icae,
  title     = {In-Context Autoencoder for Context Compression
               in a Large Language Model},
  author    = {Ge, Tao and Hu, Jing and Wang, Lei
               and Wang, Xun and Chen, Si-Qing and Wei, Furu},
  booktitle = {International Conference on Learning
               Representations},
  year      = {2024},
  url       = {https://arxiv.org/abs/2307.06945}
}

@inproceedings{cheng2024xrag,
  title     = {{xRAG}: Extreme Context Compression for
               Retrieval-Augmented Generation with One Token},
  author    = {Cheng, Xin and Wang, Xun and Zhang, Xingxing
               and Ge, Tao and Chen, Si-Qing and Wei, Furu
               and Zhang, Huishuai and Zhao, Dongyan},
  booktitle = {Advances in Neural Information Processing
               Systems},
  volume    = {37},
  pages     = {109487--109516},
  year      = {2024}
}

@inproceedings{chen2026mathflow,
  title={{MathFlow}: Enhancing the Perceptual Flow of {MLLMs}
         for Visual Mathematical Problems},
  author={Chen, Shuhang and Yuan, Hangjie and Xu, Yunqiu
          and Liu, Pengwei and Feng, Tao and Cen, Jun
          and Huang, Zeying and Yang, Yi},
  booktitle={Proceedings of the 64th Annual Meeting of the
             Association for Computational Linguistics
             (Volume 1: Long Papers)},
  pages={967--992},
  year={2026},
  publisher={Association for Computational Linguistics},
  doi={10.18653/v1/2026.acl-long.43},
  url={https://aclanthology.org/2026.acl-long.43/}
}

@inproceedings{chen2026cogflow,
  title={{CogFlow}: Bridging Perception and Reasoning through
         Knowledge Internalization for Visual Mathematical
         Problem Solving},
  author={Chen, Shuhang and Xu, Yunqiu and Xie, Junjie
          and Lu, Aojun and Feng, Tao and Huang, Zeying
          and Zhang, Ning and Sun, Yi and Yang, Yi
          and Yuan, Hangjie},
  booktitle={International Conference on Learning
             Representations},
  year={2026},
  url={https://openreview.net/forum?id=sZ0DsaRsd4}
}

@inproceedings{brown2020language,
  title={Language Models are Few-Shot Learners},
  author={Brown, Tom and Mann, Benjamin and Ryder, Nick
          and Subbiah, Melanie and Kaplan, Jared D
          and Dhariwal, Prafulla and Neelakantan, Arvind
          and Shyam, Pranav and Sastry, Girish
          and Askell, Amanda and Agarwal, Sandhini
          and Herbert-Voss, Ariel and Krueger, Gretchen
          and Henighan, Tom and Child, Rewon
          and Ramesh, Aditya and Ziegler, Daniel
          and Wu, Jeffrey and Winter, Clemens
          and Hesse, Chris and Chen, Mark
          and Sigler, Eric and Litwin, Mateusz
          and Gray, Scott and Chess, Benjamin
          and Clark, Jack and Berner, Christopher
          and McCandlish, Sam and Radford, Alec
          and Sutskever, Ilya and Amodei, Dario},
  booktitle={Advances in Neural Information Processing Systems},
  volume={33},
  pages={1877--1901},
  year={2020}
}

@inproceedings{petroni2019language,
  title={Language Models as Knowledge Bases?},
  author={Petroni, Fabio and Rockt{\"a}schel, Tim
          and Riedel, Sebastian and Lewis, Patrick
          and Bakhtin, Anton and Wu, Yuxiang
          and Miller, Alexander},
  booktitle={Proceedings of the 2019 Conference on Empirical
             Methods in Natural Language Processing and the
             9th International Joint Conference on Natural
             Language Processing},
  pages={2463--2473},
  year={2019},
  doi={10.18653/v1/D19-1250}
}

@inproceedings{ye2026align3gr,
  title={{Align$^3$GR}: Unified Multi-Level Alignment for
         {LLM}-based Generative Recommendation},
  author={Ye, Wencai and Sun, Mingjie and Chen, Shuhang
          and Wu, Wenjin and Jiang, Peng},
  booktitle={Proceedings of the AAAI Conference on
             Artificial Intelligence},
  volume={40},
  number={19},
  pages={16154--16162},
  year={2026},
  doi={10.1609/aaai.v40i19.38651}
}

\appendix

\clearpage

\startcontents[app]

\section*{\huge Appendix}
\section*{Table of Contents}
\printcontents[app]{l}{1}[2]{}

\section{Implementation Details}
\label{app:implementation}

\begin{center}
\setlength{\fboxsep}{5pt}
\fcolorbox{blue!55!black}{blue!4}{%
\parbox{\dimexpr\linewidth-2\fboxsep-2\fboxrule\relax}{%
\small
\textbf{\textcolor{blue!55!black}{Open-source implementation.}}
We release \textbf{Kadllm}, providing plug-in WideTuning modules,
GRBeam operators, a dense Qwen3.5 adapter, and benchmark scripts:
\url{https://github.com/Greek-Guardian/KADllm}.
Supported models integrate through an explicit
\texttt{prefill}/\texttt{decode} interface.}}
\end{center}

\subsection{GRBeam Recurrent Execution}
\label{app:grbeam_recurrent}

\noindent\textbf{Replay schedule.}
GRBeam uses a fixed decoding depth per batch and a beam budget
$W_t$ after level $t$. For $B$ requests, the input to the
$t$-th forward pass after prefill consists of $B W_t$ histories
of length $t$. Before sharing work among siblings, replay thus
processes $B\sum_{t=1}^{L-1}tW_t$ suffix positions.
The final selection returns the requested SID depth $L$ without
feeding the last token back into the model.

\noindent\textbf{Recurrent updates within a replay window.}
Consider one Gated DeltaNet head~\cite{yang2025gateddelta}.
Let $S_0\in\mathbb{R}^{d_k\times d_v}$ be its state in
$C_u^{(0)}$ from Equation~\ref{eq:grbeam_replay}. We use $j$ to
index tokens within a replay window of length $t$.
The query and key $q_j,k_j\in\mathbb{R}^{d_k}$ incorporate
normalization and query scaling. Given the value
$v_j\in\mathbb{R}^{d_v}$, log decay $g_j$, and update gate
$\beta_j$, the recurrence is
\begin{equation}
\begin{aligned}
\bar S_j &= \exp(g_j)S_{j-1},\\
\delta_j &= \beta_j\bigl(v_j-\bar S_j^\top k_j\bigr),\\
S_j &= \bar S_j+k_j\delta_j^\top.
\end{aligned}
\label{eq:grbeam_recurrence}
\end{equation}
The Triton kernel groups beams from the same request so that
each group loads a tile of $S_0$ once. In a two-token window,
children of the same first token can reuse its intermediate
state $S_1$ within the layer.

\noindent\textbf{Output at the last position.}
Only the output $o_t$ is needed at the end of the window.
Substituting Equation~\ref{eq:grbeam_recurrence} gives
\begin{equation}
\begin{aligned}
o_t &= S_t^\top q_t\\
    &= \bar S_t^\top q_t+\delta_t(k_t^\top q_t).
\end{aligned}
\label{eq:grbeam_terminal}
\end{equation}
The scalar $k_t^\top q_t$ scales the update vector $\delta_t$.
This avoids forming the outer product $k_t\delta_t^\top$ and
writing a final state matrix to device memory for each beam.
For $t=1$, the two projections use only the shared prefill
matrix, as in OneLA's projection replay with no prior
transitions~\cite{yang2026onela}.

\subsection{Shared-Prefix Attention and Convolution}
\label{app:grbeam_attention}

\noindent\textbf{Merging attention over two partitions.}
A beam-to-request index maps each query to the corresponding
prefix KV tensors. Following
\href{https://arxiv.org/abs/2402.05099}{Hydragen}, we group
queries across beams for the shared prefix. Separate
FlashAttention calls~\cite{dao2024flashattention2} compute
attention over the user context $p$ and the visible portion
$s$ of the beam's causal suffix. For a fixed query, let
$r_i$ be the attention logit at position $i$. Each partition
$D\in\{p,s\}$ yields a locally normalized output $o_D$ and
a log normalizer $a_D=\log\sum_{i\in D}\exp(r_i)$.
We combine them in FP32 using
\begin{equation}
\begin{aligned}
a&=\operatorname{logaddexp}(a_p,a_s),\\
o&=\exp(a_p-a)o_p+\exp(a_s-a)o_s.
\end{aligned}
\label{eq:grbeam_attention_merge}
\end{equation}
Each weight $\exp(a_D-a)$ equals the probability mass assigned
to partition $D$ by a single softmax over both partitions.
The merged output therefore equals attention over the
concatenated sequence in real arithmetic.

\noindent\textbf{Short convolution.}
A fused Triton kernel reads the last input positions needed
from the shared prefix and advances a local convolution window
as it processes the suffix. The released kernel specializes
this operation to a width-four convolution with SiLU activation
and no bias. The released Qwen3.5 adapter supports unpadded
inputs on a single device for dense text models with default
rotary position embeddings.

\subsection{SID Scoring and Inventory Constraints}
\label{app:grbeam_scoring}

\noindent\textbf{Scoring and beam selection.}
The released search interface applies log-softmax over the
adapter's output vocabulary, then masks invalid extensions
with $-\infty$ without renormalizing. For each request, it
adds the parent scores and selects the highest-scoring
extensions across all parents. If fewer than $W_t$ valid
paths remain, the interface flags unfilled slots so callers
can exclude them from the results.

\noindent\textbf{Vocabulary compaction.}
During decoding, the production SID-only head retains the
output-projection rows for the union of the level-specific
vocabulary intervals
$\mathcal{V}_{\mathrm{SID}}=\bigcup_\ell\mathcal{V}_\ell$.
This reduces both projection cost and logit storage.
For a parent context $c$ comprising the user context and
the generated SID tokens, the retained logits are unchanged.
Their softmax denominator, however, excludes non-SID tokens.
For $s\in\mathcal{V}_{\mathrm{SID}}$,
\begin{equation}
\begin{aligned}
\log p_{\mathrm{SID}}(s\mid c)
={}&\log p_{\mathrm{full}}(s\mid c)\\
&-\log P_{\mathrm{full}}
  (\mathcal{V}_{\mathrm{SID}}\mid c).
\end{aligned}
\label{eq:grbeam_sid_normalization}
\end{equation}
The correction in Equation~\ref{eq:grbeam_sid_normalization}
is constant among siblings but can differ across parents.
On the inputs used to validate our production checkpoint,
the two heads returned the same top-$k$ sequences. This
agreement need not hold for other inputs or checkpoints.
The conditional SID benchmark in
Figure~\ref{fig:h200-sid3-scaling} uses a separate scoring
protocol. It normalizes over the current level's vocabulary
before restricting each parent to its allowed children.

\noindent\textbf{Inventory lookup and updates.}
As in STATIC and FlashTrie~\cite{su2026static,anandakumar2026flashtrie},
we batch trie lookups on the accelerator. We store valid edges
and successor node IDs in tensors indexed by SID level.
Lookups produce validity masks and
successor IDs for candidate extensions. The final level needs
only the mask. We compile inventory updates asynchronously.
Each batch uses one trie snapshot throughout decoding, and
a versioned reference lets subsequent batches use a new
snapshot once it is ready. The serving index maps predicted
SIDs to items for downstream filtering and ranking.
Inventory membership alone does not establish eligibility
for a particular request~\cite{fofadiya2026routingtrie}.
The public package provides the model adapter and constraint
interfaces. The compact head, inventory trie, and snapshot
management belong to the production system.

\subsection{InterGate Configuration}
\label{app:intergate-config}
Both residual methods inject the profile only at layer~15 in our
experiments. In the reference configuration
(Table~\ref{tab:intergate-config}), static Residual Fusion averages
the four soft tokens. InterGate weights each soft token before averaging
(Equation~\ref{eq:dynamic_fusion}).

\begin{table}[!ht]
\centering\small
\caption{InterGate and Residual Fusion reference settings.}
\label{tab:intergate-config}
\begin{tabular*}{\columnwidth}{@{\extracolsep{\fill}}lr@{}}
\toprule
\textbf{Parameter} & \textbf{Value} \\
\midrule
\multicolumn{2}{@{}l}{\textit{Profile representation}} \\
User embedding dimension & 256 \\
Soft token dimension $d$ & 1,024 \\
Number of soft tokens $M$ & 4 \\
\midrule
\multicolumn{2}{@{}l}{\textit{Interaction and gating}} \\
Compatibility dimension $d_g$ & 64 \\
Gate MLP (input, hidden, output) & $256 \to 64 \to 1$ \\
Hidden activation & SiLU \\
Output activation & Sigmoid \\
\midrule
\multicolumn{2}{@{}l}{\textit{Residual fusion}} \\
Injection layer & L15 \\
Residual scale $\gamma$ & 0.01 (fixed) \\
Static aggregation & Mean pooling \\
\bottomrule
\end{tabular*}
\end{table}

\section{Continued Pretraining Data Mixture}
\label{app:cpt-mixture}
Table~\ref{tab:cpt-mixture} gives the full mixture for a single phase of
multi-task continued pretraining. For each draw, the sampler selects one
of 12 sources in proportion to its weight and samples an example uniformly
from that source with replacement. The weights sum to 1.26. The item
grounding source anchors the epoch length so that its expected number
of draws per epoch equals its available sample count. Bidirectional
grounding tasks share one source weight per entity type.

\begin{table}[ht]
\centering\small
\caption{Continued pretraining sources. Share denotes expected percentage of sampled examples, rounded per row.}
\label{tab:cpt-mixture}
\begin{tabular*}{\columnwidth}{@{\extracolsep{\fill}}lrr@{}}
\toprule
\textbf{Source and prediction task} & \textbf{Weight} & \textbf{Share (\%)} \\
\midrule
Item description $\leftrightarrow$ item SID & .65 & 51.59 \\
General instruction, reasoning, dialogue & .20 & 15.87 \\
User description $\leftrightarrow$ user SID & .15 & 11.90 \\
Product name $\to$ related product name & .03 & 2.38 \\
Video content $\to$ summary & .03 & 2.38 \\
Video content $\to$ interest points & .03 & 2.38 \\
Video description $\to$ product description & .03 & 2.38 \\
Product description $\to$ video description & .03 & 2.38 \\
Video description $\to$ creator profile & .02 & 1.59 \\
Semantic item neighbor lists & .03 & 2.38 \\
Collaborative item neighbor lists & .03 & 2.38 \\
Semantic user neighbor lists & .03 & 2.38 \\
\bottomrule
\end{tabular*}
\end{table}

Item descriptions combine a video caption with a product caption when
available. User descriptions are paired with user SIDs drawn from a
separate vocabulary. The general-language source pools OpenOneRec's
general instruction data, Opus Reasoning, and BELLE Chinese dialogue.
All three use the same source-level sampling weight in aggregate.

\par\medskip
\noindent\textbf{Role of the CPT checkpoint.}
We apply WideTuning only during multi-task continued pretraining.
Retrieval SFT starts from the resulting checkpoint and updates all
language-model parameters for personalized ad retrieval.
Before this specialization, the checkpoint already supports ad-domain
understanding and analysis: it links ad descriptions to catalog SIDs
and is trained to summarize ad content and identify the interests it
addresses. We retain this checkpoint as an advertising foundation
model that we plan to adapt to other advertising tasks and business
settings.

\subsection{Attention to Context While Reading an Item SID}
\label{app:sid_attention}
\begin{figure}[ht]
\centering
\includegraphics[width=.92\columnwidth]{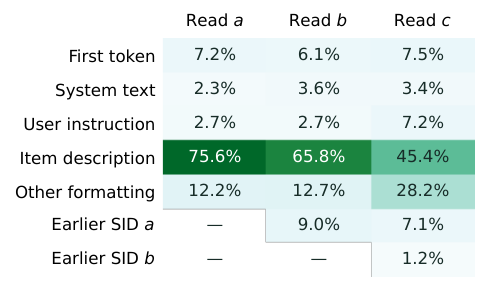}
\caption{Attention mass by source while reading each reference SID
token. Dashes indicate positions outside the preceding context.}
\label{fig:sid_attention_mass}
\end{figure}

For 384 item descriptions, we supply the reference SID prefix and
measure attention from each SID token to preceding tokens in the six
standard softmax attention layers. We exclude self-attention to the
current token, renormalize each head over earlier positions, and
average equally over examples, layers, and heads.
The item description receives the largest share at every level,
from 75.6\% at the first token to 45.4\% at the third
(Figure~\ref{fig:sid_attention_mass}).

\begin{figure*}[t]
\centering
\includegraphics[width=\textwidth]{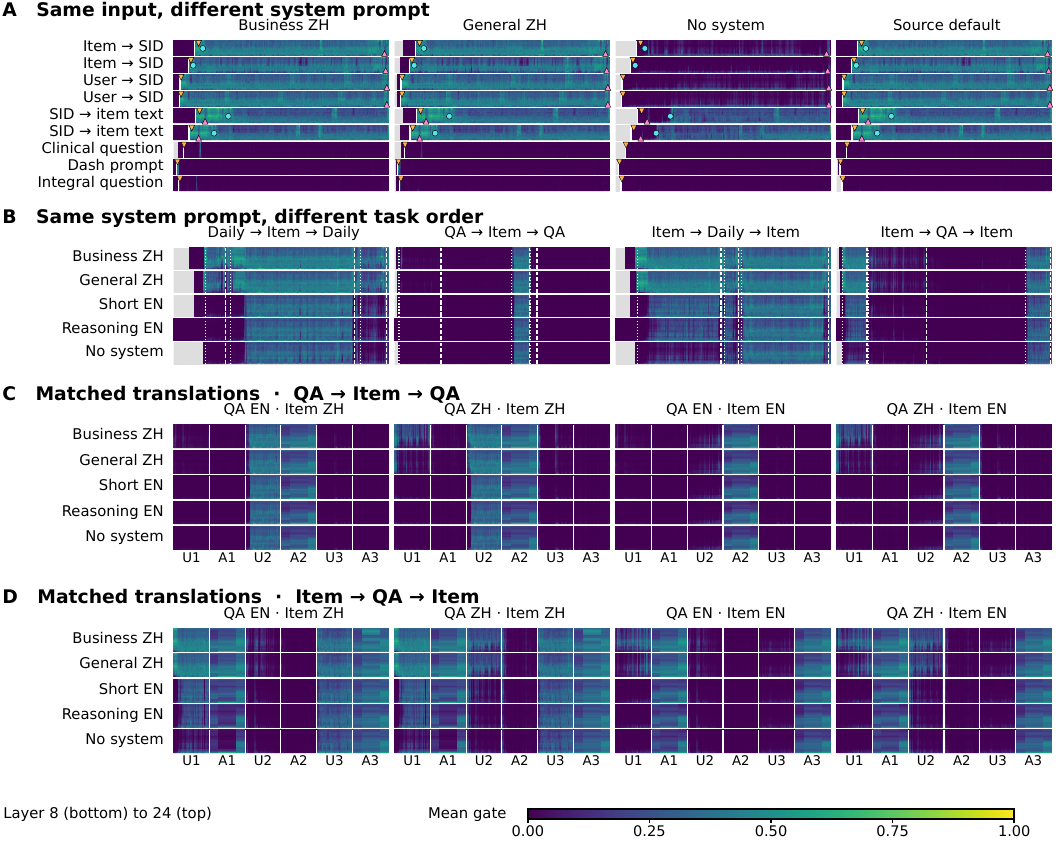}
\caption{WideTuning gates across layers and dialogue positions.
(A) Rows fix an input and reference answer. The source default is
business Chinese for the six advertising rows and reasoning English,
short English, or no system message for the last three rows, respectively.
White lines mark the user-message start. Orange downward triangles mark
the first user-text token, cyan circles the item-description field
(including its video tag), and pink upward triangles the first SID
actually read, whether in the prompt or reference answer. (B) Daily denotes everyday
Chinese questions, QA denotes OpenOneRec questions, and Item denotes
description-to-SID grounding. Dotted and dashed lines mark user text
and answer onsets. A and B preserve token spacing within each row and
column, respectively; gray denotes absent tokens. (C,D) Question and
answer translations are paired; translating the item description
preserves the target SID. Each user (U) or answer (A) segment occupies
equal display width regardless of token count. All panels share the
same gate scale.}
\label{fig:gate_context}
\end{figure*}

\subsection{How Prompt Context Modulates WideTuning Gates}
\label{app:gate_context}
We extend Table~\ref{tab:wt_gates} to all 17 widened layers of the
frozen checkpoint. Each pixel in Figure~\ref{fig:gate_context}
averages the sigmoid gate over 64 added channels at one token.
Answers are teacher-forced. Gate values describe channel activation
factors; the residual update also depends on the up and down projections.

\begin{figure*}[!t]
\centering
\includegraphics[width=\textwidth]{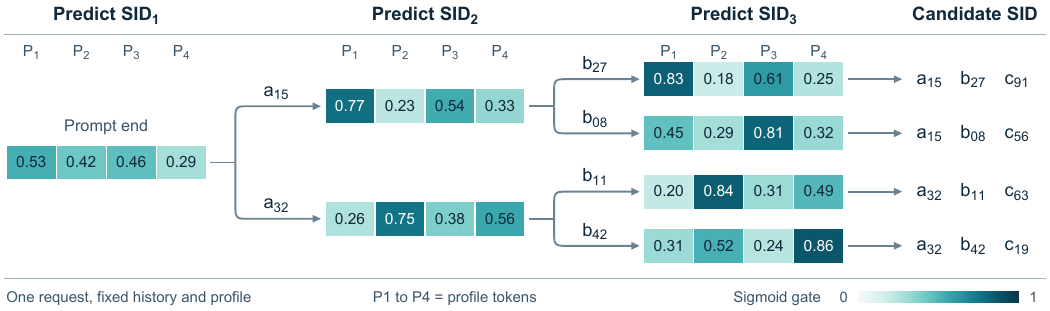}
\caption{InterGate activations during beam search for one
request. Each strip shows the sigmoid gates for soft tokens
$P_1$ through $P_4$ before predicting the next SID token. Darker
cells indicate larger gate values. Branch labels identify the
tokens added to the prefix.}
\Description{A shared gate vector at the end of the prompt branches
into two vectors for the second prediction and four for the third.
The top two paths share their first SID token. After their second
tokens diverge, the largest gate is on the first soft token for
one path and the third for the other.}
\label{fig:beam-gates}
\end{figure*}

\par\medskip
\noindent\textbf{System prompt and current task.}
During continued pretraining, both sources share a ChatML template.
Advertising examples draw a system message from a pool of 1,000 Chinese
business prompts; OpenOneRec retains its original messages, including
examples without a system prompt. The user-message marker is
followed by the role name and a newline, so user text starts three
tokens later. At the marker a causal model has seen any preceding
system prompt but none of the task text. Before any user text (A), the layer-12 gate at the user marker averages
.509 with a business Chinese prompt, .448 with a general Chinese prompt,
and .015 without a system message. The short English prompt gives .002
despite matching the general Chinese prompt in length (seven tokens).
The prefix response is reversible: under the same business prompt,
mean activation over user text goes from .015 on an OpenOneRec question
to .404 on an item request and back to .009 on the next question (B).

\par\medskip
\noindent\textbf{Language and history.}
With a short English system prompt, all-Chinese turns still show the
same task contrast ($.002\to.313\to.008$, C). Holding the English
first turn and its answer fixed, translating only the second-turn
item request from Chinese to English lowers its mean from .308 to .009.
When the English item request comes first (D), it gives .315 under the
business Chinese prompt and .005 under the short English prompt.
Thus the same grounding task can elicit quite different gate responses.
Multi-turn values average the original user tokens within a turn,
then weight two pairings equally. The plots show one pairing.
The bilingual comparisons cover two items and two questions.

\section{Where Do User Profiles Help in Generative Retrieval?}
\label{app:profile-utility}

\subsection{Context-Adaptive Gating Across Candidate Paths}
\label{app:beam-gates}

How can the same profile support different candidate paths within
a single request? During beam search, the user's history and soft
tokens remain fixed. Each distinct SID prefix, however, can
produce a different hidden state and hence a different gate vector
in Equation~\ref{eq:dynamic_gate}. Figure~\ref{fig:beam-gates}
shows four candidate paths for one request.

\par\medskip
\noindent\textbf{When do the gates diverge?}
The two upper paths share the prefix $a_{15}$ and therefore use
the same gates to predict $\sid_2$. Their gates can first differ
when predicting $\sid_3$. In the example, the largest gate falls
on $P_1$ after $(a_{15},b_{27})$ at .83 and on $P_3$ after
$(a_{15},b_{08})$ at .81. Comparing these paths holds the user,
the decoding step, and the first SID token fixed while varying
only the second token.

\par\medskip
\noindent\textbf{Gate distance by shared prefix length.}
Let $\mathbf{g}^{(k)}_i$ denote the vector of $M$ gates used to
predict $\sid_k$ from prefix $i$. For two distinct prefixes $i$
and $j$ at the same step, we define their gate distance as
\begin{equation}
  d_k(i,j) = \frac{1}{M}
  \left\|\mathbf{g}^{(k)}_i-\mathbf{g}^{(k)}_j\right\|_1 .
  \label{eq:beam-gate-distance}
\end{equation}
We count each unordered pair once and group pairs by the length
of their longest common prefix. The first prediction has a single
shared state, so it contributes no pairs.

\begin{table}[ht]
\centering\small
\caption{Mean gate distance for the request in
Figure~\ref{fig:beam-gates}. Shared length counts consecutive
matching SID tokens from the start of each prefix.}
\label{tab:beam-gate-distance}
\begin{tabular*}{\columnwidth}{@{\extracolsep{\fill}}lrrr@{}}
\toprule
\textbf{Target} & \textbf{Shared length} & \textbf{Pairs} & \textbf{Mean distance} \\
\midrule
$\sid_2$ & 0 & 1 & .355 \\
$\sid_3$ & 0 & 4 & .414 \\
$\sid_3$ & 1 & 2 & .204 \\
\bottomrule
\end{tabular*}
\end{table}

For $\sid_3$, the mean distance between paths with different first
tokens is $2.03\times$ that between paths sharing their first
token (.414 versus .204, Table~\ref{tab:beam-gate-distance}).
In this request, paths that diverge earlier differ more in their
gate values on average. Gate distance measures how much the
weights change across paths. It does not quantify the effect of
the profile on prediction accuracy.

\subsection{History Position and Semantic Prediction Level}
\label{app:profile-position}
In a separate intervention study on a Global Cross-Attention model,
we divide each example's eligible history tokens into thirds by
relative position. At layer L15, we switch one region from a shared,
non-personalized representation to the user's own profile. For each
ground-truth SID token, we measure the change in its log probability
and average over the four configurations of the other two regions.

\begin{figure}[ht]
\centering
\includegraphics[width=\columnwidth]{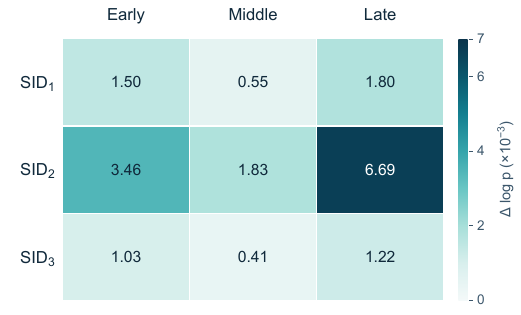}
\caption{Marginal gain in the log probability of the target SID
token when the Global Cross-Attention model uses the user's
profile in one history region at L15. Values are in units of
$10^{-3}$.}
\Description{Columns represent the early, middle, and late thirds
of the history. The second SID token has the largest gain in
each region, with gains of 3.464, 1.828, and 6.687 in units of
one thousandth, respectively.}
\label{fig:profile-utility}
\end{figure}

\noindent\textbf{Profile utility varies non-monotonically across
history positions.}
The measured mean gains across SID levels are
$1.998$, $0.930$, and $3.237$ (in units of $10^{-3}$) for the
early, middle, and late regions, respectively. The late region
yields the largest gain, but the early region also yields more
than twice the gain of the middle region. Proximity to decoding
alone therefore does not explain the observed pattern.

\par\medskip
\noindent\textbf{The second SID level accounts for much of the gain.}
Dividing the measured $\sid_2$ gain in Figure~\ref{fig:profile-utility}
by three times the measured mean gives its share of the total gain
across levels. This share is 58\%, 66\%, and 69\% in the early,
middle, and late regions, respectively. Once the first SID token
identifies a broad category, the profile may help distinguish finer
interests within it. These observations motivate conditioning
profile fusion on the current hidden state, as in InterGate.

\subsection{Number of Soft Tokens per Profile}
\label{app:soft-token-count}
With one soft token ($M=1$), InterGate can vary only the
magnitude of the profile update for a given user. With multiple
tokens, it can also change the direction of the update by
adjusting their relative weights as the SID prefix changes
(Equation~\ref{eq:dynamic_fusion}).
Each additional token requires one more gate evaluation per
position but leaves the prompt length unchanged.

\begin{table}[!ht]
\centering\small
\caption{Effect of the number of soft tokens on InterGate's
full-SID Hit@128 and single-GPU throughput.}
\label{tab:soft-token-count}
\begin{tabular*}{\columnwidth}{@{\extracolsep{\fill}}lrr@{}}
\toprule
\textbf{Soft tokens per profile} ($M$) & \textbf{Hit@128} & \textbf{Throughput/s} \\
\midrule
1 & .328 & \textbf{80.05} \\
2 & .329 & 80.01 \\
4  & \textbf{.335} & 79.92 \\
8 & .331 & 79.46 \\
16 & .325 & 78.62 \\
\bottomrule
\end{tabular*}
\end{table}

Increasing $M$ from 1 to 4 raises full-SID Hit@128 from .328
to .335 (+0.7~pp) while reducing throughput by only 0.16\%
(Table~\ref{tab:soft-token-count}). Beyond four tokens, Hit@128
changes little (.334 at $M=8$ and .332 at $M=16$), while
throughput continues to decline. We use $M=4$ in the main
experiments (Table~\ref{tab:user_information}) because it yields
the highest Hit@128 among the settings tested.

\section{Long-Form User Profile Example}
\label{app:user-profile}
\begin{figure*}[!t]
\centering
\includegraphics[width=.94\textwidth]{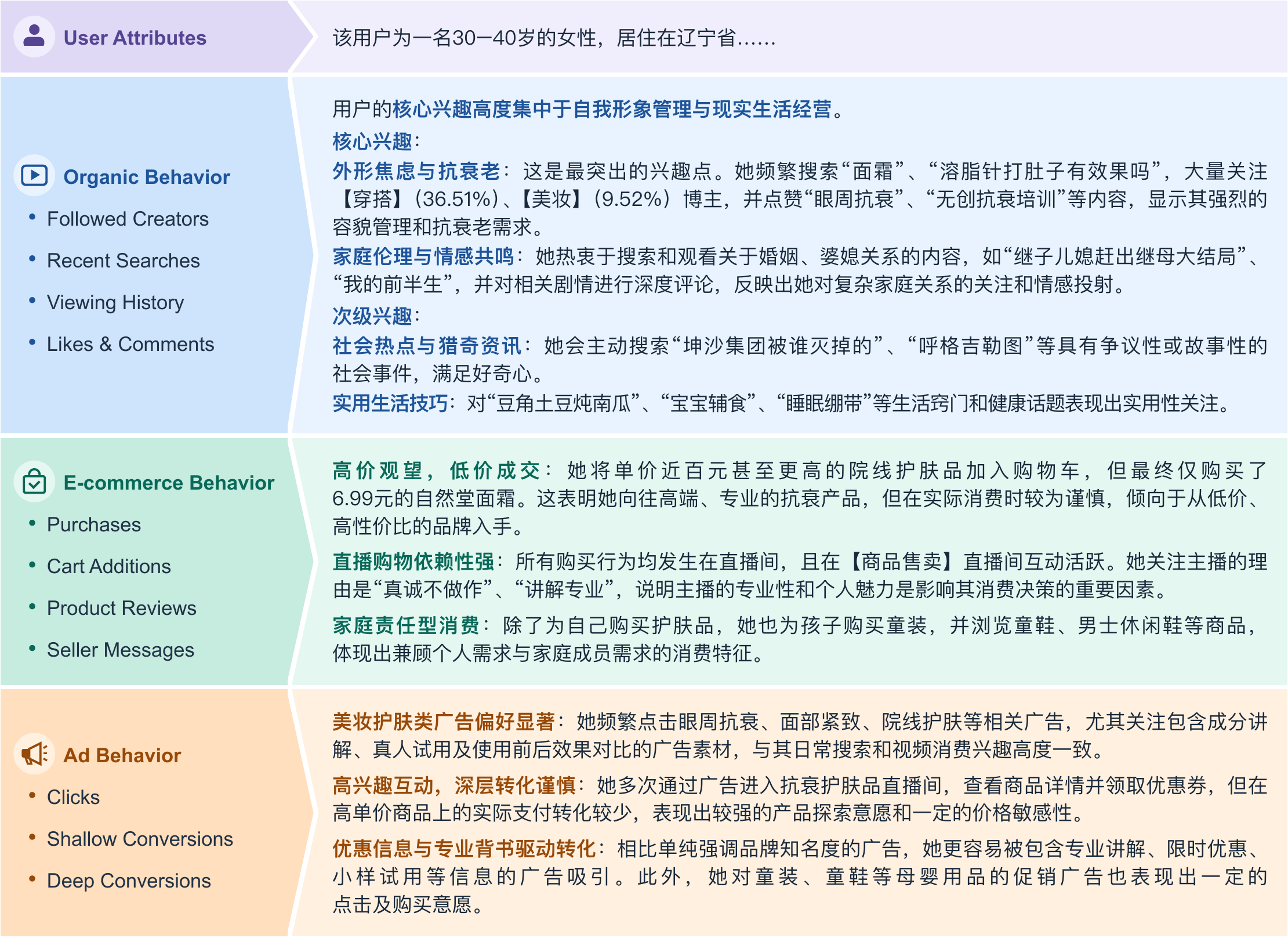}
\caption{Example of a long-form user profile. Each row pairs input
fields (left) with the corresponding profile text in Chinese (right).
The last row uses hypothetical ad interactions.}
\Description{Four rows cover user attributes, organic content,
e-commerce, and advertising. The profile describes a user's background,
interest in skincare and family dramas, and purchases during livestreams.
The illustrative advertising row describes ad clicks, coupon claims,
and purchase intent.}
\label{fig:user-profile}
\end{figure*}

The global profile $b_u$ summarizes four sources of information
about a user. Figure~\ref{fig:user-profile} follows a recurring
interest in skincare across these sources. KAD encodes the full
text offline and maps the resulting embedding to four soft
tokens jointly as shown in Equation~\ref{eq:softtoken}.

\par\medskip
\noindent\textbf{User attributes.}
Age range, gender, location, etc.

\par\medskip
\noindent\textbf{Organic behavior.}
This group describes engagement with organic content.
Typical features include followed creators, search queries,
viewing history, likes, and comments. Searches for face cream and
likes on skincare videos point to the same interest. Viewing and
commenting on family dramas reveal a separate interest that the
shopping history alone would miss.

\par\medskip
\noindent\textbf{E-commerce behavior.}
Cart additions, purchases, product reviews, and messages to
sellers describe what the user considers and buys. The user
added skincare products priced around CNY~100 or more to the
cart but purchased a CNY~6.99 face cream during a livestream.
Keeping these actions distinct separates the price range explored
from the price actually paid.

\par\medskip
\noindent\textbf{Ad behavior.}
This group records how far the user proceeds after seeing an ad.
The hypothetical example distinguishes ad clicks, shallow
conversions such as product detail views and coupon claims, and
deep conversions such as completed purchases. The user frequently
clicks skincare ads and claims coupons but rarely pays for
higher-priced products. This pattern illustrates how strong
interest in a product category can coexist with limited purchases
at higher prices.

\end{document}